\documentclass[aps,prx,onecolumn,superscriptaddress,longbibliography,nofootinbib,floatfix]{revtex4-2}
\pdfoutput=1
\usepackage[utf8]{inputenc}
\usepackage[english]{babel}
\usepackage{xcolor}
\usepackage[T1]{fontenc}
\usepackage{amsmath,amssymb,amsthm,mathtools}
\usepackage{booktabs}
\usepackage{array}
\usepackage{graphicx}
\usepackage[colorlinks=true,allcolors=blue!50!black]{hyperref}
\usepackage{colortbl}
\definecolor{okgreen}{RGB}{26,127,55}
\definecolor{badred}{RGB}{190,40,40}
\definecolor{midamber}{RGB}{176,110,0}
\newcommand{\Proved}{\textcolor{okgreen}{\ensuremath{\blacksquare}}\,proved}
\newcommand{\Refuted}{\textcolor{badred}{\ensuremath{\blacksquare}}\,refuted}
\newcommand{\Fails}{\textcolor{badred}{\ensuremath{\blacksquare}}\,fails}
\newcommand{\Partial}{\textcolor{midamber}{\ensuremath{\blacksquare}}\,partial}
\newcommand{\Open}{\textcolor{black!45}{\ensuremath{\square}}\,open}

\newtheorem{theorem}{Theorem}[section]
\newtheorem{lemma}[theorem]{Lemma}
\newtheorem{proposition}[theorem]{Proposition}
\newtheorem{corollary}[theorem]{Corollary}
\newtheorem{conjecture}[theorem]{Conjecture}
\theoremstyle{definition}

\newtheorem{remark}[theorem]{Remark}
\newtheorem{observation}[theorem]{Observation}

\newcommand{\Dq}{\mathcal D_q}
\newcommand{\tr}{\operatorname{Tr}}
\newcommand{\hh}{h_{\mathrm{hash}}}
\newcommand{\Ic}{I_c}
\newcommand{\wt}{\operatorname{wt}}
\newcommand{\E}{\mathbb E}
\newcommand{\Rb}{\bar\beta}
\newcommand{\Rbs}{\bar\beta^{*}}
\newcommand{\Eq}{\mathsf E_\pi}
\newcommand{\Rq}{\mathsf R_\pi}
\newcommand{\Fq}{\mathbb F_2}
\newcommand{\Unif}{\mathcal U}
\newcommand{\Hn}{H_{\mathrm{nat}}}
\newcommand{\Hb}{H_{\mathrm{bit}}}

\begin{document}
\sloppy

\title{On the Low-Noise Quantum Capacity of the Depolarizing Channel}

\author{Hassan Khodaiemehr}
\thanks{Contact author: hassan.khodaiemehr@ubc.ca}
\affiliation{School of Engineering, Faculty of Applied Science, The University of British Columbia (Okanagan Campus), Kelowna, British Columbia, Canada}
\author{Chen Feng}
\affiliation{School of Engineering, Faculty of Applied Science, The University of British Columbia (Okanagan Campus), Kelowna, British Columbia, Canada}

\begin{abstract}
The qubit depolarizing channel is the standard model of quantum noise. Its quantum capacity vanishes when the total error probability $q$ is at least $1/4$, but it is not known at any $q\in(0,1/4)$. At low noise the hashing rate is the natural candidate, and degenerate codes are known to improve on it by at most $O(q^2\log(1/q))$. We study whether hashing is exact at low noise through an identity in which an input beats hashing precisely when the environment learns more than the receiver about a random Pauli twirl of that input. Our results are of three kinds. First, a sharp local theory: for $q\le q_b=\frac34(2-\varrho^2)\approx0.1838$, where $\varrho$ is the plastic number, the maximally mixed input is a strict local maximizer of the $n$-letter coherent information for every $n$, and for every $q$ between $q_b$ and the hashing threshold some finite block beats hashing. Any interval of hashing optimality therefore lies in $[0,q_b]$. Second, converses that hold at every block length for broad classes of inputs. The maximally mixed state of a stabilizer code never beats hashing when $q\le(2-\sqrt3)/4\approx0.0670$, and that of a CSS code never does when $q\le q_c=\frac34\big(1-\sqrt{2\sqrt2-2}\big)\approx0.06737$. The CSS bound rests on a correlation inequality for product measures that we prove at every noise level: heavier syndrome classes are, on average, more concentrated. Further converses cover single stabilizers with arbitrary bias up to $q_b$, codes whose weight profile grows with a prescribed slope, codes of bounded check weight, and outer codes on parity blocks. The receiver-step inequality that adds the checks of a binary code one at a time holds for every code exactly when $q\le q_c$. Third, reductions and limits: the full conjecture is equivalent to a single inequality for inputs of total spin zero on the central error shell, while two natural uniform strengthenings, a sharpened receiver-step inequality for CSS codes and a strong data-processing inequality for diagonal inputs, are false.
\end{abstract}

\maketitle

\section{Introduction}

The quantum capacity of a channel is the largest rate at which quantum information can be sent through it with vanishing error. For the qubit depolarizing channel
\begin{equation}
\Dq(\rho)=(1-q)\rho+\tfrac q3\,(X\rho X+Y\rho Y+Z\rho Z),
\end{equation}
the coding theorem of Lloyd, Shor and Devetak~\cite{Lloyd97,Shor02,Devetak05} expresses the capacity, in qubits per channel use, as a regularized coherent information,
\begin{equation}
Q(\Dq)=\lim_{n\to\infty}\frac1{n\ln2}\max_\rho \Ic(\rho,\Dq^{\otimes n}),
\end{equation}
where $\Ic$ is measured in nats. The maximally mixed input attains the hashing rate $\hh(q)=1-\Hb(p)$ of Bennett, DiVincenzo, Smolin and Wootters~\cite{BDSW96}, where $p=(1-q,\tfrac q3,\tfrac q3,\tfrac q3)$ and $\Hb$ is the Shannon entropy in bits. For $q\ge1/4$ the channel is antidegradable and its capacity vanishes~\cite{LLS18}. Whether the hashing rate is the capacity for small positive $q$ has been open for three decades. The answer is known to be negative at high noise: DiVincenzo, Shor and Smolin found degenerate codes that beat hashing near the point where it vanishes~\cite{DSS98}, later constructions enlarged that region~\cite{SS07,FW08}, and the most recent improvements use permutation-symmetric inputs and their Gaussian limits~\cite{Agarwal26,BL25,Ahmed26}.

At low noise the picture is different, and much less is known. Leditzky, Leung and Smith proved that $Q(\Dq)-\hh(q)=O(q^2\log(1/q))$~\cite{LLS18}: degeneracy can offer at most a second-order advantage. No exact formula is known at any $q\in(0,1/4)$, however, and the standard tools fail for structural reasons. The channel is not degradable for $q>0$. Its complementary channel has positive capacity at every positive noise level~\cite{LW17}, which rules out the sufficient condition of Watanabe~\cite{Wat12}. The less-noisy order does not tensorize in general, as the discussion in~\cite[Section~3.1]{HRSF22} explains and as the product example of Zhu and Wang~\cite{ZW26} shows concretely, although its complete version does tensorize~\cite{HRSF22}; partial orders of this kind give bounds on capacities but have not yet given exact values~\cite{HL22}. More broadly, single-letter formulas for capacities fail in general~\cite{Hastings09,Shor04}, although the classical capacity of this particular channel is known~\cite{King03}. The question we address is the following.

\begin{conjecture}[Low-noise hashing]\label{conj:main}
There exists $q_0\in(0,1/4)$ such that $Q(\Dq)=\hh(q)$ for all $q\in[0,q_0]$.
\end{conjecture}

We do not resolve Conjecture~\ref{conj:main}. We prove it for large classes of inputs, show where it cannot hold, and reduce what remains to a sharply stated inequality that is equivalent to the conjecture itself.

\paragraph{The viewpoint.} Everything starts from an exact identity (Proposition~\ref{prop:div}). It writes the amount by which an input beats hashing as $D_E-D_B$, where $D_B$ and $D_E$ are the relative entropies of the receiver and environment outputs to fixed reference states. Both have an operational meaning: they are the information that the receiver and the environment hold about a uniformly random Pauli twirl of the input. The conjecture asserts that the receiver always learns at least as much as the environment. This makes the problem a comparison between two observers of the same random symmetry, and most of our results are ways of carrying out that comparison for a class of inputs.

\paragraph{Results.} Table~\ref{tab:summary} summarizes the status of each class of inputs.

\begin{table}[t]
\centering
\small
\renewcommand{\arraystretch}{1.3}
\setlength{\tabcolsep}{5pt}
\begin{tabular}{>{\raggedright}p{0.40\textwidth}>{\raggedright}p{0.12\textwidth}>{\raggedright}p{0.27\textwidth}>{\raggedright\arraybackslash}p{0.11\textwidth}}
\toprule
\textbf{Inputs} & \textbf{Status} & \textbf{Noise range} & \textbf{Result}\tabularnewline
\midrule
\rowcolor{black!6}\multicolumn{4}{l}{\textit{Local theory}}\tabularnewline
Perturbations of the maximally mixed input, any $n$ (strict local maximum) & \Proved & $q\le q_b\approx0.1838$ & Thm.~\ref{thm:local}\tabularnewline
Long parity directions (some finite block beats hashing) & \Fails & $q_b<q<q_{\rm hash}$ & Thm.~\ref{thm:ceiling}\tabularnewline
\rowcolor{black!6}\multicolumn{4}{l}{\textit{Code states (maximally mixed state on the code)}}\tabularnewline
Every stabilizer code & \Proved & $q\le\frac{2-\sqrt3}4\approx0.0670$ & Thm.~\ref{thm:allstab}\tabularnewline
Every CSS code & \Proved & $q\le q_c\approx0.06737$ & Thm.~\ref{thm:cssproved}\tabularnewline
Single stabilizer, any bias & \Proved & $q\le q_b$ & Thm.~\ref{thm:rankone}\tabularnewline
Weight profile of slope $\ge1/L$ & \Proved & $q<q_b$ & Thm.~\ref{thm:profile}\tabularnewline
Generators of weight $\le1/\Hb(p)$ & \Proved & all $q$ & Thm.~\ref{thm:covering}\tabularnewline
Outer codes on parity blocks & \Proved & $q\le0.0325$, $0.0210$, $0.0133$ for block length $r=12,24,48$ & Thm.~\ref{thm:parityouter}\tabularnewline
\rowcolor{black!6}\multicolumn{4}{l}{\textit{General inputs}}\tabularnewline
Nearly flat outputs & \Proved & explicit; $C\le74.2$ at $q=0.01$ & Lem.~\ref{lem:flat}\tabularnewline
Projectors of very small or very large rank & \Proved & explicit window at $q=0.01$ & Prop.~\ref{prop:proj}\tabularnewline
Diagonal inputs (local positivity of hybrid terms) & \Partial & $q=0.01$ & Thm.~\ref{thm:hybridlocal}\tabularnewline
\quad uniform sufficient conditions & \Refuted & all $0<q<3/4$ & Prop.~\ref{prop:layers}\tabularnewline
All inputs (equivalent to Conj.~\ref{conj:final}) & \Open & some $q\le q_b$ & Thm.~\ref{thm:equiv}\tabularnewline
\bottomrule
\end{tabular}
\caption{Status of the low-noise hashing conjecture by class of inputs. \Proved: $D_E\le D_B$ at every block length in the stated noise range. \Fails: hashing is beaten. \Refuted: the stated conditions are false. \Partial: proved in a restricted sense. \Open: not resolved. Here $q_{\rm hash}\approx0.1893$ is the zero of the hashing rate.}
\label{tab:summary}
\end{table}

The local theory of Section~\ref{sec:local} comes from an exact random-walk representation of the environment curvature. It gives a threshold $q_b=\frac34(2-\varrho^2)=0.18384\ldots$, where $\varrho$ is the plastic number, up to which the maximally mixed input is a strict local maximum at every block length, and a matching construction that beats hashing on finite blocks for every $q$ between $q_b$ and the hashing threshold. Any interval on which the conjecture holds therefore lies in $[0,q_b]$.

For stabilizer codes (Section~\ref{sec:stab}) both divergences become classical entropies of the error modulo a group, and we prove converses for several families. CSS codes receive a separate treatment in Section~\ref{sec:css}, which is the most complete part of the paper. There the gain of a code state is bounded by a purely classical comparison for two binary linear codes: the equivocation of a code over the binary symmetric channel against the information carried by its syndrome. Through a sandwich of weight enumerators and the MacWilliams identity, this comparison reduces to a correlation inequality for product measures. We prove that inequality at every noise level. The proof replaces each noisy observation by an erasure observation, which can only make the posterior more concentrated, and then counts the codewords that survive a random set of revealed coordinates with Harris's inequality. The same idea, applied to a binary lift of the Pauli group, shows that no stabilizer code state beats hashing for $q\le(2-\sqrt3)/4$. We also determine the exact range of a step-by-step receiver inequality: it holds for every code precisely when $q\le q_c$, while a sharpened form of it, which would follow from Griffiths' inequalities alone, fails uniformly.

Sections~\ref{sec:general} and~\ref{sec:diag} treat general and diagonal inputs. For diagonal inputs we obtain local positivity of the natural hybrid decomposition, and we show by an explicit family of states built from two adjacent Hamming layers that the uniform sufficient conditions one would like to use are false at every noise level. Section~\ref{sec:red} reduces the full problem to inputs with a large symmetry group. Section~\ref{sec:open} states the inequality that is equivalent to Conjecture~\ref{conj:main} together with the questions that remain, and Section~\ref{sec:discussion} discusses what the results say about the problem as a whole.

\paragraph{Conventions.} Several arguments rely on certified finite computations of explicit constants; we say where this happens, and Appendix~\ref{app:numerics} lists them. Statements labelled as observations report computations on finite samples. The values they quote are specific to the samples described in the text or in Appendix~\ref{app:numerics}, and they are not used in any proof.

\section{Notation and the divergence form of the hashing gap}\label{sec:setup}

Throughout we write
\begin{equation}
\lambda=1-\tfrac{4q}3,\qquad p=\big(1-q,\tfrac q3,\tfrac q3,\tfrac q3\big),\qquad
\beta=2\sqrt{(1-q)q/3}+\tfrac{2q}3,\qquad \gamma=\ln\frac{1-q}{q/3}.
\end{equation}
The quantity $\beta$ is the Bhattacharyya overlap between $p$ and its translate by any non-identity Pauli operator. Entropies and relative entropies are measured in nats. We write $\Hn(p)$ and $\Hb(p)=\Hn(p)/\ln2$ for the Shannon entropy of $p$ in nats and in bits, and $\hh=1-\Hb(p)$. Unless stated otherwise we assume $0<q<3/4$, which keeps $\gamma$ finite and all entries of $p$ positive; at $q=0$ the channel is the identity, $D_E=0$ below, and every statement is checked directly. We set $f(x)=\ln2-h\big(\tfrac{1+x}2\big)=\sum_{k\ge1}\frac{x^{2k}}{2k(2k-1)}$, where $h$ is the binary entropy in nats.

We use the Stinespring dilation of $\Dq^{\otimes n}$ whose Kraus operators are $\sqrt{p(e)}\,P_e$, indexed by Pauli strings $e$, and denote the receiver and environment outputs by $B^n$ and $E^n$. The reference states are $\tau_B=I/2$ and $\tau_E=\mathrm{diag}(p)$ in the error basis. For a positive operator $\sigma$ and a Hermitian $\Delta$ the Bogoliubov--Kubo--Mori metric is
\begin{equation}
g_\sigma(\Delta)=\int_0^\infty\tr\big[\Delta(\sigma+s)^{-1}\Delta(\sigma+s)^{-1}\big]\,ds=\sum_{ij}|\Delta_{ij}|^2\,k(\sigma_i,\sigma_j),\qquad k(a,b)=\frac{\ln a-\ln b}{a-b},
\end{equation}
written in an eigenbasis of $\sigma$ and restricted to its support, with the convention $k(a,a)=1/a$. When $\tr\Delta=0$ it is the second derivative of $t\mapsto D(\sigma+t\Delta\|\sigma)$ at $t=0$. Two standard properties are used repeatedly: $g_\sigma$ is decreasing in $\sigma$ in the operator order, and $k(a,b)\le(ab)^{-1/2}$, the logarithmic mean being at least the geometric mean.

\begin{proposition}[Divergence form]\label{prop:div}
For every input $\rho$ on $n$ qubits,
\begin{equation}
\Ic(\rho,\Dq^{\otimes n})=n\,\hh(q)\ln2-D_B+D_E,\qquad
D_B=D(B^n\|\tau_B^{\otimes n}),\quad D_E=D(E^n\|\tau_E^{\otimes n}).
\end{equation}
\end{proposition}

\begin{proof}
The receiver entropy is $S(B^n)=n\ln2-D_B$. The diagonal of $E^n$ in the error basis equals $p^{\otimes n}$ for every input, because $\tr(\rho P_e^\dagger P_e)=1$; consequently $-\tr E^n\ln\tau_E^{\otimes n}=n\Hn(p)$ and $S(E^n)=n\Hn(p)-D_E$. Since $n\hh\ln2=n\ln2-n\Hn(p)$, the identity follows from $\Ic=S(B^n)-S(E^n)$.
\end{proof}

The two divergences have an operational reading. If a uniformly random Pauli operator is applied to the input, the receiver output is conjugated by that operator and the environment output by a diagonal sign matrix, and both conjugations fix the respective references. The Holevo quantity of an orbit of states under a group that fixes the average equals the relative entropy of any member to the average. Consequently $D_B$ and $D_E$ are the amounts of information that the receiver and the environment carry about a random Pauli twirl of the input, and Conjecture~\ref{conj:main} asserts that the receiver always learns at least as much.

\begin{lemma}[Slack, tensor powers, monotonicity]\label{lem:slack}
The following hold.
(a) If $\sup_\rho\big[\Ic(\rho,\Dq^{\otimes n})-n\hh\ln2\big]=o(n)$ and $\hh(q)\ge0$, then $Q(\Dq)=\hh(q)$.
(b) If $Q(\Dq)=\hh(q)$, then $D_E\le D_B$ for every $n$ and every $\rho$.
(c) For a fixed input, $D_B$ is nonincreasing and $D_E$ is nondecreasing in $q\in[0,3/4]$. In particular, if $D_E\le D_B$ holds at $q_*$ for some family of inputs, it holds for that family at every $q\le q_*$.
\end{lemma}

\begin{proof}
Part (a) follows by dividing by $n\ln2$ and passing to the limit; the hashing rate is achievable whenever it is nonnegative. For part (b), suppose $\delta=D_E-D_B>0$ for some input $\rho$ on $n$ qubits. Both divergences are additive on product inputs with product references, and $\rho^{\otimes k}$ therefore has gain $k\delta$ in nats, which forces $Q\ge\hh+\delta/(n\ln2)$. For part (c), the family is a semigroup: $\mathcal D_{q_*}=\mathcal D_r\circ\Dq$ with $1-\tfrac43q_*=(1-\tfrac43r)(1-\tfrac43q)$. Because $\mathcal D_r^{\otimes n}$ fixes $I/2^n$, data processing gives $D_B(q_*)\le D_B(q)$. The joint environment of the concatenation is the output of a dilation of $\mathcal D_{q_*}^{\otimes n}$. It retains the environment of $\Dq^{\otimes n}$ as a marginal, it is related to the minimal environment of $\mathcal D_{q_*}^{\otimes n}$ by an isometry, and both maps send the output of the maximally mixed input to the corresponding reference. Data processing therefore gives $D_E(q)\le D_E(q_*)$.
\end{proof}

Part (a) is used throughout: every reduction below may lose an amount that is sublinear in the block length, but nothing more.

\section{Local theory at every block length}\label{sec:local}

We perturb the maximally mixed input along Pauli strings and write $\rho_\varepsilon=2^{-n}\big(I+\varepsilon\sum_{s\ne0}x_sP_s\big)$. The receiver curvature is elementary, because $\Dq^{\otimes n}(P_s)=\lambda^{\wt(s)}P_s$. The environment curvature requires more care, and the next lemma gives it an exact probabilistic form.

\begin{lemma}[Walk representation]\label{lem:walk}
For a Pauli string of weight $w$ the environment contributes $h_E(w)\,x_s^2$ to the Hessian, where
\begin{equation}
h_E(w)=\beta^w\,\E\,g(\gamma S_w),\qquad g(x)=\frac{x}{2\sinh(x/2)},\quad g(0)=1,
\end{equation}
and $S_w$ is the sum of $w$ independent steps equal to $+1$ or $-1$ with probability $a=\sqrt{(1-q)q/3}/\beta$ each and to $0$ with probability $\ell=(2q/3)/\beta$.
\end{lemma}

\begin{proof}
The complementary channel maps the perturbation $2^{-n}P_s$ to the matrix with entries $\sqrt{p(e)p(f)}\,\tr(P_eP_sP_f^\dagger)/2^n$, which vanish unless $P_f^\dagger P_e\propto P_s$. Distinct strings therefore occupy disjoint entries and the Hessian is diagonal in $s$. On identity sites the contribution is $\sum_u\tau_u=1$. Consider a site on which $P_s$ acts as $Z$; the other two cases are identical by symmetry. The nonzero entries are $(I,Z)$ and $(Z,I)$, of modulus $\sqrt{(1-q)q/3}$, and $(X,Y)$ and $(Y,X)$, of modulus $q/3$. After division by $(\tau_i\tau_j)^{1/2}$ these entries carry weights $\sqrt{(1-q)q/3}$ and $q/3$ for each orientation, whose total is $\beta$; normalized, they form the step law of $S_w$. The logarithmic ratio $\ln(\tau_i/\tau_j)$ equals $\pm\gamma$ on the first pair and $0$ on the second, and summed over the string it equals $\gamma S_w$. The lemma follows from $k(\tau_i,\tau_j)\sqrt{\tau_i\tau_j}=g\big(\ln(\tau_i/\tau_j)\big)$.
\end{proof}

\begin{theorem}[Local maximality at every block length]\label{thm:local}
For every $n$,
\begin{equation}
\Ic(\rho_\varepsilon)-n\hh\ln2=-\frac{\varepsilon^2}2\sum_sx_s^2\Big[\lambda^{2\wt(s)}-h_E\big(\wt(s)\big)\Big]+O(\varepsilon^3),\qquad h_E(w)\le\beta^w.
\end{equation}
Let $q_b$ be the unique root of $\beta=\lambda^2$ in $(0,1/4)$, given in closed form by Proposition~\ref{prop:qb}. For $q<q_b$ the receiver and environment curvatures $g_B=\sum_sx_s^2\lambda^{2\wt(s)}$ and $g_E=\sum_sx_s^2h_E(\wt(s))$ satisfy
\begin{equation}
g_B-g_E\ge\Big(1-\frac\beta{\lambda^2}\Big)\,g_B
\end{equation}
for every $n$ and every traceless direction. At $q=q_b$ one still has $g_E<g_B$ for every nonzero traceless direction. Consequently, for every $q\in[0,q_b]$ and every $n$, the maximally mixed input is a strict local maximizer of $\Ic(\cdot,\Dq^{\otimes n})$.
\end{theorem}

\begin{proof}
The receiver Hessian is $\sum_sx_s^2\lambda^{2\wt(s)}$ because the reference is isotropic. The environment Hessian is given by Lemma~\ref{lem:walk}, and $g\le1$ gives $h_E(w)\le\beta^w\le(\beta/\lambda^2)\lambda^{2w}$ for $w\ge1$ whenever $\beta\le\lambda^2$, which is the displayed inequality. At $q=q_b$, where $\beta=\lambda^2$, the inequality $h_E(w)<\beta^w$ is strict for every finite $w\ge1$, because $\Pr(S_w\ne0)>0$ and $g(x)<1$ for $x\ne0$. At $q=0$ the environment output is constant and the claim is immediate.
\end{proof}

The comparison of curvatures is relative. In absolute terms the gap in a weight-$n$ direction is at most $\lambda^{2n}$, which tends to zero; there is no positive gap independent of the dimension in that normalization.

The threshold has a closed form in terms of the plastic number $\varrho$, the real root of $\varrho^3=\varrho+1$.

\begin{proposition}[Closed form of $q_b$]\label{prop:qb}
At $q=q_b$ the shrinking factor $\lambda_b=1-\tfrac43q_b$ is the real root of $\lambda^3+\lambda^2-1=0$, and $\lambda_b=1/\varrho=\varrho^2-1$, where
\begin{equation}
\varrho=\sqrt[3]{\frac{9+\sqrt{69}}{18}}+\sqrt[3]{\frac{9-\sqrt{69}}{18}} .
\end{equation}
Consequently
\begin{equation}
q_b=\frac34\big(2-\varrho^2\big)=0.18384175031498\ldots
\end{equation}
\end{proposition}

\begin{proof}
Write $q=\frac34(1-\lambda)$. Then $1-q=\frac{1+3\lambda}4$ and $\frac q3=\frac{1-\lambda}4$, and
\begin{equation}
\beta=\tfrac12\Big(\sqrt{(1+3\lambda)(1-\lambda)}+1-\lambda\Big).
\end{equation}
The equation $\beta=\lambda^2$ becomes $\sqrt{(1+3\lambda)(1-\lambda)}=(2\lambda-1)(\lambda+1)$. For $q\in(0,1/4)$ we have $\lambda\in(\frac23,1)$, the right side is positive, and squaring loses nothing. A direct expansion gives
\begin{equation}
(2\lambda-1)^2(\lambda+1)^2-(1+3\lambda)(1-\lambda)=4\lambda\,(\lambda^3+\lambda^2-1).
\end{equation}
The cubic $\lambda^3+\lambda^2-1$ is increasing on $(0,\infty)$, and its only positive root lies in $(\frac23,1)$. The substitution $\lambda=1/x$ turns it into $x^3-x-1=0$, whose real root is $\varrho$ by Cardano's formula. Finally $\varrho(\varrho^2-1)=1$ gives $1/\varrho=\varrho^2-1$, and $q_b=\frac34(1-\lambda_b)=\frac34(2-\varrho^2)$.
\end{proof}

The bound $h_E(w)\le\beta^w$ is sharp on the exponential scale. At fixed $q\in(0,3/4)$ the normalized walk spreads by the central limit theorem and $g$ vanishes at infinity, which gives $h_E(w)/\beta^w\to0$. The next theorem shows, however, that $h_E(w)^{1/w}\to\beta$, and this is enough to show that the threshold cannot be improved.

\begin{theorem}[Sharpness of the threshold]\label{thm:ceiling}
Let $q\in(q_b,1/4)$. For every even $w$ one has $h_E(w)\ge\beta^w/(2(w+1))$. Consequently, whenever $(\beta/\lambda^2)^w>2(w+1)$, the direction $P_s$ with $\wt(s)=w$ has positive curvature, and for $q\in(q_b,q_{\mathrm{hash}})$ with $q_{\mathrm{hash}}=0.189289624915$ some block of $w$ qubits satisfies $\max_\rho\Ic(\rho)>w\,\hh\ln2$. Any interval on which Conjecture~\ref{conj:main} holds is therefore contained in $[0,q_b]$. Explicitly, among even weights, $w=1040$ suffices at $q=0.185$, where $(\beta/\lambda^2)^{1040}=2099.73\ldots>2082$, and $w=234$ suffices at $q=0.188$, where $(\beta/\lambda^2)^{234}=475.51\ldots>470$.
\end{theorem}

\begin{proof}
Since $g\ge0$ and $g(0)=1$, Lemma~\ref{lem:walk} gives $h_E(w)\ge\beta^w\Pr[S_w=0]$. Conditioned on $j$ nonzero steps with $j$ even, the probability that they cancel is $\binom j{j/2}2^{-j}\ge1/(j+1)\ge1/(w+1)$, and it vanishes for odd $j$. Summing over even $j$,
\begin{equation}
\Pr[S_w=0]\ge\frac1{w+1}\sum_{j\ \mathrm{even}}\binom wj\ell^{w-j}(2a)^j=\frac{(\ell+2a)^w+(\ell-2a)^w}{2(w+1)}\ge\frac1{2(w+1)}
\end{equation}
for even $w$, because $\ell+2a=1$. For odd $w$, ending with a zero step gives $\Pr[S_w=0]\ge\ell\Pr[S_{w-1}=0]\ge\ell/(2w)$. Together with $h_E(w)\le\beta^w$, this gives $h_E(w)^{1/w}\to\beta$ along all $w$ for fixed $0<q<3/4$. The block length needed depends on $q$: at $q=0.185$, for instance, single-qubit directions are still locally optimal, since $q_1>0.2116$ by Proposition~\ref{prop:qw} below.
\end{proof}

\begin{proposition}[Single-weight thresholds]\label{prop:qw}
For each $w\ge1$ the equation $h_E(w)=\lambda^{2w}$ has exactly one root $q_w$ in $(q_b,1/4)$. Below $q_w$ the weight-$w$ curvature of the gain is negative, and above it positive. The thresholds decrease strictly, $q_1>q_2>\cdots$, and $q_w\to q_b$. Certified enclosures give $q_w\in(k_w,k_w+1)\cdot10^{-5}$ with
\begin{equation}
(k_1,\dots,k_8)=(21167,\,20634,\,20370,\,20167,\,20017,\,19894,\,19794,\,19709).
\end{equation}
\end{proposition}

\begin{proof}
\emph{Uniqueness.} Applying Lemma~\ref{lem:slack}(c) to the inputs $(I+\varepsilon P)/2^n$ and letting $\varepsilon\to0$ shows that $h_E(w)$ is nondecreasing in $q$, while $\lambda^{2w}$ decreases strictly. The difference $h_E(w)-\lambda^{2w}$ is therefore strictly increasing. It is negative at $q_b$ by Theorem~\ref{thm:local}. At $q=1/4$ one has $\beta=\tfrac23$ and $\lambda^2=\tfrac49$, and positivity follows from $\beta A_w^{1/w}\ge\beta A_1>\tfrac23\cdot0.81>\tfrac49$ whenever $A_w^{1/w}\ge A_1$. This holds for every even $w$ and every odd $w\ge9$ by the next two steps, and the certified enclosures settle $w\le8$.

\emph{A moment representation.} Let $K$ have density $\frac\pi2\operatorname{sech}^2(\pi k)$, with $\pi$ the circle constant in this proof. The substitution $u=e^{2\pi k}$ gives $\E e^{ixK}=\Gamma\big(1+\tfrac{ix}{2\pi}\big)\Gamma\big(1-\tfrac{ix}{2\pi}\big)=g(x)$. Consequently $A_w:=h_E(w)/\beta^w=\E X^w>0$ with $X=\ell+(1-\ell)\cos(\gamma K)$. On $[q_b,1/4]$, $\ell$ increases and $\gamma$ decreases with $q$, and since $g$ decreases on $[0,\infty)$, the values at $q=0.183$ give $X\ge2\ell-1>-0.571$ and $A_1=\ell+(1-\ell)g(\gamma)>0.81$.

\emph{Consecutive roots.} For odd $w$, $A_w\le\E|X|^w$, and the strict increase of the $L^p$ norms of the nonconstant variable $|X|$ gives $A_w^{1/w}<A_{w+1}^{1/(w+1)}$. For even $w$, Jensen's inequality gives $b:=A_w^{1/w}\ge A_1$, and $y=X/b>-0.706$. For even $w\ge8$ the polynomial $wy^{w+1}-(w+1)y^w+1$ is nonnegative on $y>-0.706$: on $y\ge0$ its minimum is $0$ at $y=1$, and on $y<0$ it is at least $1-0.706^w(w+1+0.706w)>0$, which holds at $w=8$ and improves with $w$. Taking expectations with $\E y^w=1$ gives $\E y^{w+1}>1$, that is $A_{w+1}^{1/(w+1)}>A_w^{1/w}$. In both cases, at $q=q_w$ one has $h_E(w+1)>\lambda^{2(w+1)}$, and uniqueness gives $q_{w+1}<q_w$ for every odd $w$ and every even $w\ge8$. The remaining cases follow from the disjoint enclosures, which were obtained by evaluating the sign of $h_E(w)-\lambda^{2w}$ at both ends of each interval in interval arithmetic. Finally, $h_E(w)^{1/w}\to\beta$ by Theorem~\ref{thm:ceiling} and the remark after its proof, which forces $q_w\to q_b$.
\end{proof}

\begin{figure}[t]
\centering
\includegraphics[width=\textwidth]{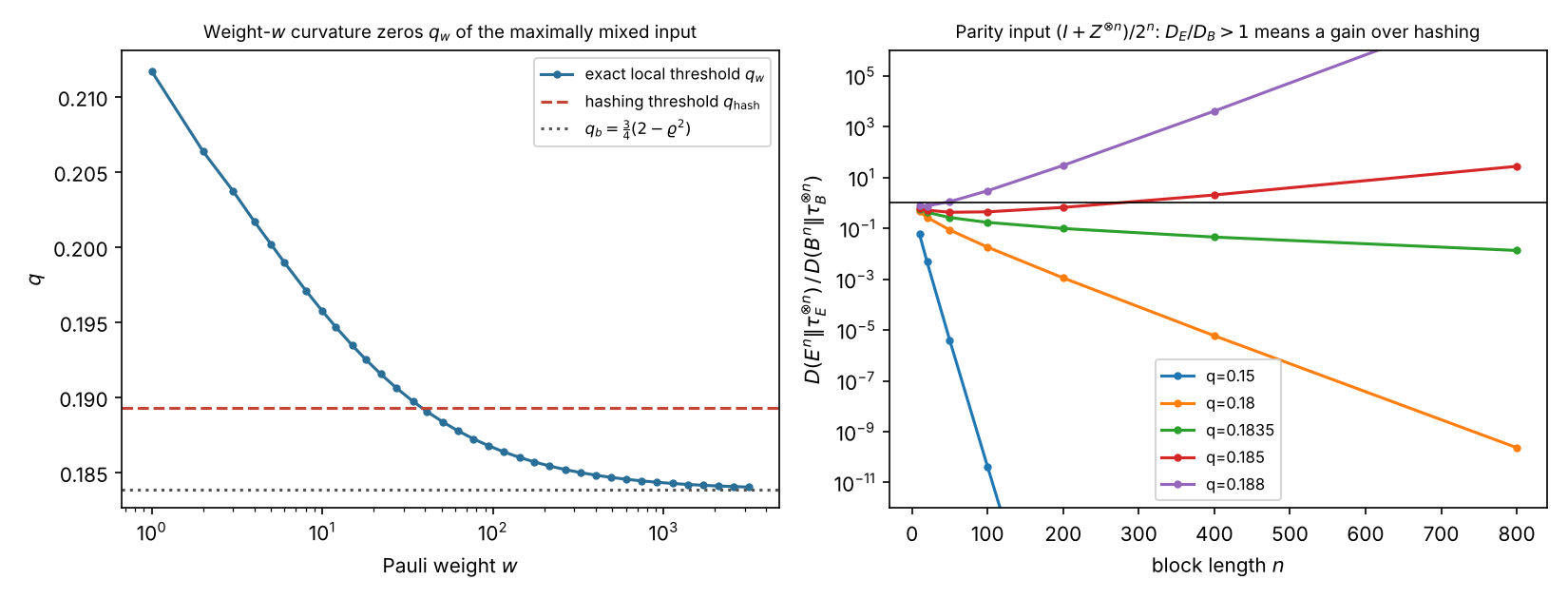}
\caption{Left: the single-weight local thresholds $q_w$ of Proposition~\ref{prop:qw}, which converge to $q_b$ from above. Right: the ratio $D_E/D_B$ for the parity input $(I+Z^{\otimes n})/2^n$ as a function of the block length; a ratio above one means a gain over hashing.}
\label{fig:local}
\end{figure}

\begin{observation}\label{obs:qw}
Numerically $q_{10}=0.19573$, $q_{100}=0.18664$ and $q_{3000}=0.18402$ (Figure~\ref{fig:local}). Along the family $(I+\varepsilon Z^{\otimes n})/2^n$ with $\varepsilon=1$, which we evaluated exactly for $n$ up to $800$ through a decomposition into $2\times2$ blocks, the ratio $D_E/D_B$ grows exponentially in $n$ when $q=0.185$ or $q=0.188$. For $q\le q_b$ the same ratio is at most $0.595$ for every $\varepsilon\ne0$ once $n\ge10$ (Corollary~\ref{cor:parityratio}), but it can be close to one for very short blocks: at $n=1$, $\varepsilon=1$ and $q=0.1835$ the input is pure, and
\begin{equation}
\frac{D_E}{D_B}=\frac{\Hn(p)-h(2q/3)}{\ln2-h(2q/3)}=\frac{0.3067064\ldots}{0.3215988\ldots}=0.9536926\ldots
\end{equation}
\end{observation}

The thresholds $q_w$ are exact thresholds of local optimality in the weight-$w$ direction. Below $q_w$ the Hessian is negative in that direction. At $q=q_w$ it vanishes, and the quartic term decides. In the notation of the proof of Theorem~\ref{thm:rankone}, a pair with $d=\tanh x$ contributes to $D_E$ the coefficients
\begin{equation}
a_1=\frac{(1-d^2)x}{2d},\qquad a_2=\frac{(1-d^2)\big[d-(1-d^2)x\big]}{8d^3},\qquad \frac{a_2}{a_1^2}=\frac{\cosh^2x-x\coth x}{2x^2}\ge\frac13
\end{equation}
of $t=\varepsilon^2$ and $t^2$, read by continuity at $x=0$. The inequality is strict for $x>0$, by $\cosh^2x>1+x^2$ and $x\coth x\le1+x^2/3$. When the quadratic terms agree, $\E a_1=\lambda^{2w}/2$, and Jensen's inequality gives $\E a_2>(\E a_1)^2/3=\lambda^{4w}/12$, which is the quartic coefficient of $D_B=f(\varepsilon\lambda^w)$. The gain is therefore positive at fourth order, and the maximally mixed input is not a local maximum at $q=q_w$.

\section{Stabilizer-code inputs}\label{sec:stab}

For stabilizer inputs both divergences become classical entropies of the error relative to a group, and the comparison can be carried out with combinatorial tools. Codes of CSS type are treated separately in Section~\ref{sec:css}. Let $S$ be an $[[n,k]]$ stabilizer group with $m=n-k$ independent generators. We identify Pauli operators modulo phase with $\mathbb F_2^{2n}$, equipped with the symplectic form $\langle\cdot,\cdot\rangle$ that records whether two Pauli operators anticommute, and $S^\perp$ denotes the symplectic complement of $S$. This differs from the ordinary dot product used for binary codes in Section~\ref{sec:css}. We denote the independent and identically distributed error by $E$.

\begin{proposition}[Exact criterion]\label{prop:stabcrit}
For the input $\Pi_S/2^k$ one has $D_B=m\ln2-H(E\bmod S^\perp)$ and $D_E=H(E\mid E\bmod S)$.
\end{proposition}

\begin{proof}
The receiver output equals $\sum_\sigma\Pr(\sigma)\,\Pi_\sigma/2^k$, where $\sigma=E\bmod S^\perp$ is the syndrome; hence $S(B)=k\ln2+H(\sigma)$. The environment output has entries $\sqrt{p(e)p(f)}\,\tr(\Pi_SP_f^\dagger P_e)/2^k$, which vanish unless $e+f\in S$. It is therefore block diagonal over cosets of $S$, and each block is a Gram matrix of rank one whose eigenvalue is $\Pr(E\in c+S)$. Hence $S(E)=H(E\bmod S)$, and Proposition~\ref{prop:div} completes the proof.
\end{proof}

Two elementary bounds will serve as building blocks. The first is the rate bound $\Ic\le k\ln2$: a code can beat hashing only if $m<n\Hb(p)$. The second pair consists of an upper bound on the environment divergence and a lower bound on the receiver divergence.

\begin{lemma}[Environment bound]\label{lem:envZ}
With $A_S(x)=\sum_{g\in S}x^{\wt(g)}$ one has $D_E\le\ln A_S(\beta)\le A_S(\beta)-1$.
\end{lemma}

\begin{proof}
Write $C=E\bmod S$. Bounding the Shannon entropy by the R\'enyi entropy of order one half and then applying Jensen's inequality to the logarithm,
\begin{equation}
H(E\mid C)\le\E_C\,H_{1/2}(E\mid C)\le\ln\sum_C\Big(\sum_{e\in C}\sqrt{p(e)}\Big)^2=\ln\sum_{g\in S}\sum_e\sqrt{p(e)p(e+g)}=\ln A_S(\beta).
\end{equation}
The equality groups pairs of errors by their difference; the inner sum factorizes over sites into factors $1$ and $\beta$.
\end{proof}

\begin{lemma}[Receiver chain rule]\label{lem:chain}
For any independent generating set $\{g_j\}$ one has $D_B\ge\sum_jf\big(\lambda^{\wt(g_j)}\big)$, and $f(x)\ge x^2/2$.
\end{lemma}

\begin{proof}
The syndrome bits are $s_j=\langle E,g_j\rangle$. By the chain rule $D_B=\sum_j\big[\ln2-H(s_j\mid s_{<j})\big]\ge\sum_j\big[\ln2-H(s_j)\big]$, and $s_j$ has bias $\E(-1)^{s_j}=\lambda^{\wt(g_j)}$.
\end{proof}

The comparison of the two lemmas leads to a condition on how the weights of a code are distributed. Let $w_1\le\dots\le w_m$ denote the weights of a basis of $S$ chosen greedily, each element of minimal weight among those independent of the previous ones.

\begin{theorem}[Weight profile]\label{thm:profile}
Let $0<q<q_b$ and $L=\log_2(\lambda^2/\beta)>0$. If $w_j\ge j/L$ for every $j$, then $D_E\le D_B$. Consequently, if a stabilizer code beats hashing, some index $j$ violates this condition, and then
\begin{equation}
d_S\le w_j<\frac jL\le\frac mL<\frac{n\Hb(p)}L,
\end{equation}
where $d_S$ is the least weight of a nonzero element of $S$. Since $\Hb(p)/L\sim2q$ as $q\to0$, such a code contains a nonzero stabilizer of weight below $2qn(1+o(1))$, and, because $w_j\ge1$, at least $j>L$ independent elements of weight below $j/L$.
\end{theorem}

\begin{proof}
An element $g\in S$ whose highest greedy index is $j$ is independent of $g_1,\dots,g_{j-1}$; by the greedy choice its weight is at least $w_j$. Hence $\ln A_S(\beta)\le A_S(\beta)-1\le\sum_j2^{j-1}\beta^{w_j}$. The hypothesis gives $2^{j-1}\beta^{w_j}\le\lambda^{2w_j}/2\le f(\lambda^{w_j})$ for each $j$, and Lemmas~\ref{lem:envZ} and~\ref{lem:chain} conclude. The displayed chain uses $w_j\ge d_S$, $j\le m$ and the rate bound.
\end{proof}

The slope $1/L$ matters: a weight profile that grows linearly with a smaller slope is not covered by Theorem~\ref{thm:profile}.

A second consequence of the rate bound concerns codes with sparse generators. A site outside the support of $S$ carries an unencoded qubit and contributes no gain, and both $\Ic$ and $n\hh$ are additive over support-disjoint factors.

\begin{theorem}[Bounded check weight]\label{thm:covering}
Let a stabilizer group be decomposed into support-disjoint indecomposable factors. A factor on $n_i$ sites with $m_i$ independent generators can beat hashing only if every basis of it has average weight larger than $1/\Hb(p)$, and larger than $c/\Hb(p)$ if every site of the factor is acted on by at least $c$ elements of the basis. In particular, a stabilizer group that has a generating set of elements of weight at most $1/\Hb(p)$, which equals $10.35$ at $q=0.01$ and $76.97$ at $q=0.001$, never beats hashing.
\end{theorem}

\begin{proof}
For a basis $\{g_j\}$ of a factor, $c\,n_i\le\sum_j\wt(g_j)$, and the rate bound applied to the factor requires $m_i<n_i\Hb(p)$; dividing by $m_i$ gives the first claim. For the second, project each generator onto the support of each factor. The projections lie in the factor, have no larger weight, and span it, and a basis can be extracted from them. Every site of the factor is acted on by some element of that basis, and the first claim with $c=1$ applies.
\end{proof}

The restriction to bases cannot be dropped. On five qubits let $S$ consist of all even-weight $Z$ strings. This group is indecomposable, and its fifteen nonzero elements act on every site eight times with mean weight $40/15$. At $q=0.1892$ its code state has $\Ic/\ln2=0.0025270\ldots$, which exceeds $5\hh=0.0016509\ldots$, although $40/15<8/\Hb(p)$.

The next result covers the simplest degenerate structure, a single stabilizer, with an arbitrary bias between its two syndrome spaces.

\begin{theorem}[Single stabilizer]\label{thm:rankone}
Let $P$ be a Pauli string of weight $w\ge1$ and $\rho_\varepsilon=(I+\varepsilon P)/2^n$ with $\varepsilon\in[-1,1]$. Then $D_E(\rho_\varepsilon)\le D_B(\rho_\varepsilon)$ for every $q\in[0,q_b]$.
\end{theorem}

\begin{proof}
The environment output is block diagonal in the pairs $\{e,eP\}$. For a pair with probabilities $u$ and $v$, write $d=|u-v|/(u+v)$; the block equals $\begin{psmallmatrix}u&\varepsilon'\sqrt{uv}\\ \varepsilon'^*\sqrt{uv}&v\end{psmallmatrix}$ with $|\varepsilon'|=|\varepsilon|$, and a short computation of its eigenvalues gives
\begin{equation}
D_E(\varepsilon)=\sum_{\rm pairs}(u+v)\Big[f\big(\sqrt{d^2+(1-d^2)\varepsilon^2}\big)-f(d)\Big],\qquad D_B(\varepsilon)=f(\varepsilon\lambda^w).
\end{equation}

\emph{Reduction to the endpoint.} Put $t=\varepsilon^2$. The function $f(\sqrt y)=\sum_ky^k/(2k(2k-1))$ has nonnegative coefficients, and $y=d^2+(1-d^2)t$ is affine in $t$ with nonnegative coefficients. Hence $D_E$ is a power series in $t$ with nonnegative coefficients that vanishes at $t=0$, the quotient $D_E(t)/t$ is nondecreasing, and $D_E(\varepsilon)\le\varepsilon^2D_E(1)$. On the receiver side $D_B(\varepsilon)\ge\varepsilon^2\lambda^{2w}/2$.

\emph{The endpoint as a walk average.} At $\varepsilon=1$ the environment divergence is the expected binary entropy of the posterior on $\{e,eP\}$. Under the untilted error law this equals $\E\,\phi_0(\gamma S/2)$ with $\phi_0(y)=\ln(2\cosh y)-y\tanh y$. Reweighting each step by $e^{-\gamma S/2}$ produces the symmetric walk of Lemma~\ref{lem:walk} with total weight $\beta$ per step, and symmetrization gives
\begin{equation}
D_E(1)=\beta^w\,\E\,F(\gamma S_w/2),\qquad F(x)=\cosh x\ln(2\cosh x)-x\sinh x.
\end{equation}

\emph{Fourier positivity.} A direct computation gives $F-F''=\operatorname{sech}$. Since $F$ and $F''$ are integrable, $(1+k^2)\hat F(k)=\pi\operatorname{sech}(\pi k/2)>0$. Writing $\Omega(k)=\ell+2a\cos(k\gamma/2)$, which takes values in $[-1,1]$, we have $\E F(\gamma S_w/2)=\frac1{2\pi}\int\hat F(k)\Omega(k)^w\,dk$, and for $w\ge2$ the inequality $\Omega^w\le\Omega^2$ yields $\E F(\gamma S_w/2)\le c_2(q):=\E F(\gamma S_2/2)$.

\emph{Weights two and higher.} At $q=q_b$ one has $\beta=\lambda^2$, and a forty-digit evaluation of the finite sum defining $c_2$ gives $c_2(q_b)=0.4847981215<\tfrac12$. Therefore, for $\varepsilon\ne0$, $D_E(\varepsilon)\le\varepsilon^2c_2\lambda^{2w}<\varepsilon^2\lambda^{2w}/2\le D_B(\varepsilon)$; both sides vanish at $\varepsilon=0$.

\emph{Weight one.} Here $c_1(q_b)=0.539$, and the previous step does not apply. Put $q_+=0.18385>q_b$, $a=1-q_+$, $b=q_+/3$ and $\lambda=a-b$. The coefficient of $t$ in $D_E$ is $A=h_E(1)/2=b+\frac{ab}{a-b}\ln\frac ab$, and all coefficients sum to $B=D_E(1)=\Hn(p)-h(2b)$. Since every coefficient is nonnegative, $D_E(t)\le At+(B-A)t^2$ on $[0,1]$, while $D_B(t)\ge\lambda^2t/2+\lambda^4t^2/12$. The lower bound on $(D_B-D_E)/t$ obtained in this way is affine in $t$, and its endpoint values are
\begin{equation}
\frac{\lambda^2}2-A=0.05207\ldots>0,\qquad\frac{\lambda^2}2+\frac{\lambda^4}{12}-B=0.00481\ldots>0 .
\end{equation}
Hence $D_E<D_B$ for all $t\in(0,1]$ at $q_+$, and equality holds at $t=0$.

\emph{Lower noise.} Lemma~\ref{lem:slack}(c) extends the conclusion from $q_b$, or from $q_+$ in the case $w=1$, to all smaller $q$.
\end{proof}

The same argument bounds the ratio of the two divergences, which is the content of Observation~\ref{obs:qw} for long parity checks.

\begin{corollary}\label{cor:parityratio}
Let $q\le q_b$, $\varepsilon\in[-1,1]\setminus\{0\}$ and $\rho_\varepsilon=(I+\varepsilon P)/2^n$ with $\wt(P)=w$. Then $D_E/D_B\le2c_k(q_b)$ for every even $k\le w$, where $c_k(q)=\E F(\gamma S_k/2)$. Numerically $c_2(q_b)<0.4848$ and $c_{10}(q_b)<0.2972$; the ratio is therefore below $0.97$ for $w\ge2$ and below $0.595$ for $w\ge10$.
\end{corollary}

\begin{proof}
At $q_b$ one has $\beta=\lambda^2$, and the Fourier argument gives $\Omega^w\le\Omega^k$ for even $k\le w$, whence $D_E(\varepsilon)\le\varepsilon^2D_E(1)\le\varepsilon^2\lambda^{2w}c_k$, while $D_B(\varepsilon)\ge\varepsilon^2\lambda^{2w}/2$. For $q<q_b$, Lemma~\ref{lem:slack}(c) makes $D_E$ smaller and $D_B$ larger, and the bound persists.
\end{proof}

Codes built around a certified part can be treated incrementally. Let $A$ be a set of sites, let $R=\{g\in S:\mathrm{supp}\,g\subseteq A\}$, and let $G=\langle g_1,\dots,g_t\rangle$ complete a basis of $S$ modulo $R$. For a Pauli operator $h$ write $\wt_{\rm out}(h)=|\mathrm{supp}\,h\setminus A|$.

\begin{theorem}[Peeling]\label{thm:peel}
One has
\begin{equation}
D_E(S)-D_E(R)\le\ln\sum_{h\in G}\beta^{\wt_{\rm out}(h)},\qquad D_B(S)-D_B(R)\ge\sum_if\big(\lambda^{\wt(g_i)}\big),
\end{equation}
where each $g_i$ may first be multiplied by elements of $R$. Every nonzero $h\in G$ satisfies $\wt_{\rm out}(h)\ge1$.
\end{theorem}

\begin{proof}
The environment increment equals $H(E\bmod R\mid E\bmod S)$. As in Lemma~\ref{lem:envZ}, the R\'enyi bound and Jensen's inequality reduce it to the logarithm of a sum, over differences $h\in G$, of Bhattacharyya overlaps between the law of $E\bmod R$ and its translate by $h$. Since $R$ is supported in $A$, this law factorizes; the part on $A$ contributes an overlap at most one by the Cauchy--Schwarz inequality, and the part outside $A$ contributes exactly $\beta^{\wt_{\rm out}(h)}$. On the receiver side the syndrome splits as $(s_R,y)$ and the increment equals $t\ln2-H(y\mid s_R)\ge\sum_i\big[\ln2-H(y_i)\big]$; replacing $g_i$ by $g_ir$ with $r\in R$ shifts $y$ by a function of $s_R$ and leaves $H(y\mid s_R)$ unchanged. Finally, a nonzero $h\in G$ with $\wt_{\rm out}(h)=0$ would be supported in $A$ and would belong to $R$, contradicting independence modulo $R$.
\end{proof}

When the certified part consists of several disjoint blocks, the overlaps on the blocks can be retained rather than bounded by one.

\begin{theorem}[Disjoint blocks]\label{thm:blocks}
Let $R=\bigoplus_iR_i$ be supported on disjoint blocks $A_i$, and let $\nu_i$ denote the law of $E|_{A_i}\bmod R_i$. Then
\begin{equation}
D_E(S)-D_E(R)\le\ln\sum_{h\in G}\beta^{\wt_{\rm out}(h)}\prod_iB_i(h_i),\qquad B_i(h_i)=\sum_x\sqrt{\nu_i(x)\nu_i(x+h_i)}.
\end{equation}
If $h_i\in R_i$, in particular if $h_i=0$, then $B_i(h_i)=1$. Otherwise a symplectic character separating $h_i$ from $R_i$ exists, and each block overlap obeys $B_i(h_i)\le\sqrt{1-\lambda^{2\delta_i}}$, where $\delta_i$ is the least weight of an operator that commutes with $R_i$ and anticommutes with $h_i$, as well as $B_i(h_i)\le\sum_{u\in R_i}\beta^{\wt(h_i+u)}$.
\end{theorem}

\begin{proof}
The first inequality follows as in Theorem~\ref{thm:peel}, keeping the exact block factors. For the first bound on $B_i$, let $T$ be an operator of the stated kind. The observable $(-1)^{\langle E,T\rangle}$ is well defined modulo $R_i$ and has mean $\lambda^{\wt T}$ under $\nu_i$ and $-\lambda^{\wt T}$ under its translate; the total variation distance between the two laws is therefore at least $\lambda^{\wt T}$, and the Bhattacharyya coefficient is at most the square root of one minus its square. For the second bound, expand $\sqrt{\sum_ra_r\sum_sb_s}\le\sum_{r,s}\sqrt{a_rb_s}$ and reindex.
\end{proof}

A last tool compares a code with codes that differ from it by a few generators. Adding one independent generator raises $D_B$ by $\ln2-H(\text{new syndrome bit}\mid\text{old syndrome})$ and raises $D_E$ by the conditional entropy $H(E\bmod S\mid E\bmod S')$ of a binary choice; both increments lie in $[0,\ln2]$.

\begin{theorem}[One logical per parity block]\label{thm:parityouter}
Consider inner blocks $\langle Z^{\otimes r}\rangle$ with logical operator $h=X_1X_2$ and an outer code generated by $t$ independent products of the operators $h_i$ on $m$ blocks. Then
\begin{equation}
\mathrm{margin}(S)\ge\max\Big\{m\,\mu_{\rm block}-(m-t)\ln2,\ m\,\mu_{\rm par}-t\ln2\Big\}\ge\frac m2\big(\mu_{\rm block}+\mu_{\rm par}-\ln2\big),
\end{equation}
where $\mathrm{margin}=D_B-D_E$, and $\mu_{\rm block}$ and $\mu_{\rm par}$ are the margins of $\langle Z^{\otimes r},X_1X_2\rangle$ and of $\langle Z^{\otimes r}\rangle$. The last bound does not depend on $t$. Table~\ref{tab:parity} lists its value at several points; it is positive in each case. Consequently every outer code on these logical operators is certified, for every $m$, at all $q\le0.0325$ when $r=12$, at all $q\le0.0210$ when $r=24$, and at all $q\le0.0133$ when $r=48$.
\end{theorem}

\begin{table}[t]
\centering
\begin{tabular}{ccccc}
\toprule
$r$&$q$&$\mu_{\rm par}$&$\mu_{\rm block}$&$(\mu_{\rm block}+\mu_{\rm par}-\ln2)/2$\\
\midrule
12&0.0325&0.184310816&0.692852563&0.092008099\\
24&0.0210&0.134027979&0.693729237&0.067305018\\
48&0.0133&0.092639568&0.692255639&0.045874013\\
24&0.0100&0.292369642&0.915077835&0.257150148\\
\bottomrule
\end{tabular}
\caption{Margins, in nats, entering Theorem~\ref{thm:parityouter}. At the first and third points $\mu_{\rm block}<\ln2=0.693147\ldots$, and the average bound is needed.}
\label{tab:parity}
\end{table}

\begin{proof}
The group $S$ lies between $R=\bigoplus_i\langle Z^{\otimes r}\rangle$ and the product code $\bigoplus_i\langle Z^{\otimes r},h_i\rangle$, which has $m-t$ further generators. Applying the single-generator comparison repeatedly and using additivity on product codes gives the two bounds inside the maximum, and the maximum dominates their average, in which the terms in $t$ cancel. The margins are finite sums. For syndrome signs $x,y\in\{\pm1\}$ of $Z^{\otimes r}$ and $X_1X_2$ the syndrome law is $\tfrac14(1+x\lambda^r+y\lambda^2+xy\lambda^r)$, which gives $D_B=\ln|S|-H(\text{syndrome})$, and $D_E=\sum_eP(e)\ln\big(\sum_{s\in S}P(e+s)/P(e)\big)$, where the first two sites are enumerated separately and the remaining $r-2$ sites are grouped by the numbers $i$, $j$, $k$ of labels $I$, $Z$ and $\{X,Y\}$, with multiplicity $(r-2)!\,2^k/(i!\,j!\,k!)$. We checked these sums against exhaustive enumeration for $r=3,4$. Lemma~\ref{lem:slack}(c) extends each certified point to lower noise.
\end{proof}

The rate bound alone settles part of this range. The number of generators per site is $(m+t)/(rm)\in[1/r,2/r]$. When $\Hb(p)\le1/r$, as for $r=24$ at $q=0.001$, where $\Hb(p)=0.0130$, the rate bound excludes every such code. When $\Hb(p)>2/r$, as for $r=24$ at $q=0.01$, where $\Hb(p)=0.0966$, the rate test is inconclusive for all of them, and Theorem~\ref{thm:parityouter} is needed. All these codes are of CSS type. At the noise levels of Table~\ref{tab:parity}, which lie below $q_c$, Theorem~\ref{thm:cssproved} already settles the sign of their gain; Theorem~\ref{thm:parityouter} adds a quantitative margin, linear in $m$.

\begin{remark}
Concatenation with repetition inner codes, the mechanism behind the high-noise results of~\cite{DSS98}, is excluded at low noise by the rate bound alone: such codes have rate at most $1/r$ and cannot beat hashing when $\Hb(p)\le(r-1)/r$. For a single outer check acting as a logical operator $h$ on $m$ inner blocks, the exact receiver increment equals $\E f\big(\prod_ib_h(s_i)\big)=\sum_kM_k^m/(2k(2k-1))$ with $M_k=\E\,b_h(s)^{2k}$, where $b_h(s)$ is the bias of the logical outcome given the inner syndrome.
\end{remark}

\section{CSS codes, stabilizer codes and a collision inequality}\label{sec:css}

For codes of Calderbank--Shor--Steane (CSS) type the quantum comparison is bounded by two classical ones. This section develops that classical problem, proves the correlation inequality to which it reduces, and extends the method to all stabilizer codes.

\subsection{Reduction to binary linear codes}

Throughout this section $\pi=2q/3$ and $\lambda=1-2\pi=1-\tfrac43q$, in agreement with Section~\ref{sec:setup}. Let $V\subseteq\Fq^n$ be a binary linear code of dimension $m$ with generator matrix $G$, and let $e\in\Fq^n$ have independent $\mathrm{Bernoulli}(\pi)$ entries. Here $V^\perp$ is taken with respect to the ordinary dot product. Put
\begin{equation}
\Eq(V)=H(e\mid e\bmod V),\qquad \Rq(V)=m\ln2-H(eG^\top).
\end{equation}
The first quantity is the equivocation of the code $V$ for a uniform message sent over the binary symmetric channel $\mathrm{BSC}(\pi)$. The second is the information carried by the syndrome of $e$ with respect to the checks $G$. We write $A_C(x)=\sum_{c\in C}x^{|c|}$ for the weight enumerator of a set $C\subseteq\Fq^n$.

\begin{proposition}[CSS codes]\label{prop:css}
Let $S=S_X\oplus S_Z$ be a CSS stabilizer group, with $S_X$ and $S_Z$ identified with binary codes. For the code state $\Pi_S/2^k$,
\begin{equation}
D_E-D_B\le\big[\Eq(S_X)-\Rq(S_X)\big]+\big[\Eq(S_Z)-\Rq(S_Z)\big].
\end{equation}
\end{proposition}

\begin{proof}
Write the error as $E=(e_x,e_z)$. Each of $e_x$ and $e_z$ has independent $\mathrm{Bernoulli}(\pi)$ entries, although the two are correlated through $Y$ errors. For a CSS group, $E\bmod S=(e_x\bmod S_X,\,e_z\bmod S_Z)$. By Proposition~\ref{prop:stabcrit}, monotonicity of conditional entropy and subadditivity,
\begin{equation}
D_E=H(e_x,e_z\mid e_x\bmod S_X,\,e_z\bmod S_Z)\le\Eq(S_X)+\Eq(S_Z).
\end{equation}
The syndrome consists of the outcomes $e_xG_Z^\top$ of the $Z$-type checks and $e_zG_X^\top$ of the $X$-type checks, and subadditivity gives $D_B\ge\Rq(S_Z)+\Rq(S_X)$. Only the marginal laws of $e_x$ and $e_z$ enter, and the four terms can be regrouped as stated.
\end{proof}

Proposition~\ref{prop:css} is an inequality, not an identity: it discards the correlation between bit and phase errors. On one qubit with $S_X=\Fq$, $S_Z=0$ and $q=0.18$, the input is pure, the left side equals $\Hn(p)-\ln2=-0.0240\ldots$, and the right side equals $2h(\pi)-\ln2=+0.0407\ldots$; even the signs differ. The classical inequality $\Eq(V)\le\Rq(V)$ for all $V$ would nevertheless imply that no CSS code state beats hashing, whatever the weights of its checks. Conversely, the quantum statement implies a classical one at a slightly smaller crossover probability.

\begin{proposition}[A converse]\label{prop:cssconverse}
Suppose that at some $q\in(0,3/4)$ every CSS code state satisfies $D_E\le D_B$. Then $\mathsf E_a(V)\le\mathsf R_a(V)$ for every binary linear code $V$, where $a=q/(3-2q)$.
\end{proposition}

\begin{proof}
Take $S_X=V$ and $S_Z=0$. Then $E\bmod S=(e_x\bmod V,e_z)$, and $D_E=H(e_x\mid e_x\bmod V,e_z)$. Conditional on $e_z$, the bits of $e_x$ are independent, with crossover probability $a$ where the phase bit is $0$ and $1/2$ where it is $1$. Each such channel is a degradation of $\mathrm{BSC}(a)^{\otimes n}$, and the equivocation of a uniform codeword can only grow under degradation; hence $\mathsf E_a(V)\le D_E$. The syndrome of the $X$-type checks is $e_zG^\top$, and $D_B=\Rq(V)$. Finally $a\le\pi$, and adding independent noise to the syndrome gives $\Rq(V)\le\mathsf R_a(V)$.
\end{proof}

The classical comparison has a symmetric form.

\begin{lemma}[Duality identity]\label{lem:dualid}
For every binary linear code $V$ of dimension $m$, $\Rq(V)=m\ln2-nh(\pi)+\Eq(V^\perp)$. Consequently $\Eq(V)\le\Rq(V)$ is equivalent to
\begin{equation}\label{eq:dualineq}
I_\pi(V^\perp)+\Eq(V)\le n\,\big(\ln2-h(\pi)\big),
\end{equation}
where $I_\pi(V^\perp)$ is the mutual information between a uniform codeword of $V^\perp$ and its image under $\mathrm{BSC}(\pi)^{\otimes n}$.
\end{lemma}

\begin{proof}
The syndrome $eG^\top$ is in bijection with the coset $e\bmod V^\perp$, and $H(e\bmod V^\perp)=H(e)-\Eq(V^\perp)$. For a uniform codeword $X$ of $V^\perp$ one has $H(X+e)=(n-m)\ln2+H(e\bmod V^\perp)$, and hence $I_\pi(V^\perp)=(n-m)\ln2-\Eq(V^\perp)$. Substituting both identities into $\Eq(V)\le\Rq(V)$ gives~\eqref{eq:dualineq}.
\end{proof}

Equality holds in~\eqref{eq:dualineq} for $V=0$. For $V=\Fq^n$ the inequality reads $2h(\pi)\le\ln2$, which shows that it is a statement about low noise.

\begin{lemma}[R\'enyi bound]\label{lem:renyiclassical}
Let $\Rb=2\sqrt{\pi(1-\pi)}$, the Bhattacharyya coefficient of $\mathrm{Bernoulli}(\pi)$ and its complement, which satisfies $\Rb^2+\lambda^2=1$. For every binary linear code $V$, $\Eq(V)\le\ln A_V(\Rb)$.
\end{lemma}

\begin{proof}
This is the argument of Lemma~\ref{lem:envZ} for the classical error $e$. Bounding the Shannon entropy by the R\'enyi entropy of order one half and applying Jensen's inequality, $H(e\mid e\bmod V)\le\ln\sum_C\big(\sum_{x\in C}\sqrt{P(x)}\big)^2=\ln\sum_{v\in V}\sum_x\sqrt{P(x)P(x+v)}=\ln\sum_{v\in V}\Rb^{|v|}$, where $P$ is the law of $e$ and $C$ ranges over the cosets of $V$.
\end{proof}

\subsection{A sandwich and the field-doubling inequality}

Put $\Rbs=\frac{1-\Rb}{1+\Rb}$. More generally, we write $x^*=\frac{1-x}{1+x}$ for $x\in(0,1)$, the parameter that appears in the MacWilliams transform. The following elementary theorem reduces the classical comparison to a single lower bound on the syndrome information.

\begin{theorem}[Sandwich]\label{thm:sandwich}
Assume $\Rb\le\sqrt2-1$. If a binary linear code $V$ satisfies
\begin{equation}\label{eq:star}
\Rq(V)\;\ge\;\ln A_V(\Rbs),
\end{equation}
then $\Eq(V)\le\ln A_V(\Rb)\le\ln A_V(\Rbs)\le\Rq(V)$, and in particular $\Eq(V)\le\Rq(V)$.
\end{theorem}

\begin{proof}
The first inequality is Lemma~\ref{lem:renyiclassical}. The second holds because $A_V$ is increasing and $\Rb\le\Rbs$ exactly when $\Rb\le\sqrt2-1$. The third is the hypothesis.
\end{proof}

Inequality~\eqref{eq:star} has three equivalent forms. To state the third, write $\Rbs=\zeta^2$ and $\zeta=\tanh\theta$. A short computation gives $\lambda=2\zeta/(1+\zeta^2)=\tanh2\theta$. Let $P_\theta$ be the product law on $\Fq^n$ whose entries have sign mean $\tanh\theta$, that is, $\Pr(x_i=1)=\frac{1-\zeta}2$. Then $P_{2\theta}\propto P_\theta^2$ is the law of $e$. On the syndrome classes of $V$, which are the cosets of $V^\perp$, let $\tilde\mu$ be the class law of $P_\theta$ and $\mu$ the class law of $P_{2\theta}$. Thus $\mu$ is the law of the syndrome of $e$.

\begin{proposition}[Equivalent forms]\label{prop:starforms}
The following are equivalent: (i) inequality~\eqref{eq:star}; (ii) $\Eq(V^\perp)\ge\ln A_{V^\perp}(\Rb)-n\big[\ln(1+\Rb)-h(\pi)\big]$; (iii) $H(\mu)\le H_2(\tilde\mu)$, where $H_2$ denotes the collision entropy.
\end{proposition}

\begin{proof}
By the MacWilliams identity~\cite{MacWilliams63,MacWilliamsSloane77}, $A_V(\Rbs)=2^m(1+\Rb)^{-n}A_{V^\perp}(\Rb)$. Inserting this and Lemma~\ref{lem:dualid} into~\eqref{eq:star} gives (ii). For (iii), note that $\Rq(V)=m\ln2-H(\mu)$. Two independent draws from $P_\theta$ lie in the same class exactly when their sum, which has sign mean $\zeta^2$, lies in $V^\perp$. Hence $\sum_s\tilde\mu_s^2=2^{-m}A_V(\zeta^2)$, and~\eqref{eq:star} reads $m\ln2-H(\mu)\ge m\ln2-H_2(\tilde\mu)$.
\end{proof}

Form (iii) is a statement about two coarse-grainings of one product measure: doubling the field cannot raise the Shannon entropy of the syndrome above the collision entropy of the syndrome at the original field. A variational argument reduces it to a correlation inequality. Let
\begin{equation}
\Lambda_V(x)=\sum_{v\in V}\zeta^{|v|}(-1)^{\langle v,x\rangle}.
\end{equation}
By Poisson summation, $\Lambda_V(x)=2^m\tilde\mu(s)$, where $s$ is the syndrome class of $x$; in particular $\Lambda_V>0$.

\begin{proposition}[Harmonic reduction]\label{prop:harmonic}
If
\begin{equation}\label{eq:H}
\E_{x\sim P_{2\theta}}\big[\Lambda_V(x)^{-1}\big]\cdot\E_{x\sim P_\theta}\big[\Lambda_V(x)\big]\le1,
\end{equation}
then~\eqref{eq:star} holds for $V$. Inequality~\eqref{eq:H} is equivalent to $\mathrm{Cov}_{s\sim\tilde\mu}(r_s,\tilde\mu_s)\ge0$, where $r_s=\sum_{x\in s}P_\theta(x)^2/\tilde\mu_s^2$ is the collision probability within the class $s$.
\end{proposition}

\begin{proof}
Let $\Unif$ be the uniform law on syndromes and $\psi=2^m\tilde\mu$ the density of $\tilde\mu$ with respect to it. The variational formula for relative entropy~\cite{Petz88} with test function $\ln\psi$, followed by Jensen's inequality for $-\ln$, gives
\begin{equation}
\Rq(V)=D(\mu\|\Unif)\ge\E_\mu\ln\psi\ge-\ln\E_\mu[\psi^{-1}].
\end{equation}
Here $\E_\mu[\psi^{-1}]$ is the first factor in~\eqref{eq:H}, and the second factor equals $\E_\Unif[\psi^2]=A_V(\zeta^2)=A_V(\Rbs)$. Under~\eqref{eq:H} the right side is therefore at least $\ln A_V(\Rbs)$. For the second claim, write $N_s=\sum_{x\in s}P_\theta(x)^2$. Then~\eqref{eq:H} reads $\big(\sum_sN_s/\tilde\mu_s\big)\big(\sum_s\tilde\mu_s^2\big)\le\sum_sN_s$. With $r_s=N_s/\tilde\mu_s^2$ and $\sum_s\tilde\mu_s=1$ this is $\E_{\tilde\mu}[r]\,\E_{\tilde\mu}[\tilde\mu]\le\E_{\tilde\mu}[r\tilde\mu]$.
\end{proof}

The covariance form has a transparent meaning. Classes of large mass are those that contain a likely error, and within such a class the mass is concentrated on that error. Classes far from the origin have small mass, spread over many comparable errors. Inequality~\eqref{eq:H} asserts that, on average, these two features go together. The pointwise version, that $r_s$ and $\tilde\mu_s$ are similarly ordered, is false. For $V^\perp=\langle110\rangle$ and $t=(1-\zeta)/(1+\zeta)\in(0,1)$, the class $\{100,010\}$ has mass proportional to $2t$ and collision probability $\frac12$, while the lighter class $\{001,111\}$ has mass proportional to $t+t^3$ and collision probability $(1+t^4)/(1+t^2)^2>\frac12$. The averaged form is what we now prove.

\subsection{Proof of the collision inequality}

The proof rests on two observations. The first compares a noisy binary observation with an erasure observation; the second counts the codewords that survive a random set of revealed coordinates.

\begin{lemma}[Erasure comparison]\label{lem:erasure}
Let $X$ be a random variable, let $U=(-1)^{X_i}$ be one of its binary coordinates, and let $C$ be further observations of $X$. Compare two ways of observing $U$, independently of everything else: a noisy sign $U\xi$, where $\xi=\pm1$ has mean $\zeta\in[0,1]$, and an erasure observation that reveals $U$ with probability $p=\zeta^2$ and outputs a blank otherwise. For every real function $F$ of $X$, the expected squared posterior mean of $F$ is at least as large after the erasure observation as after the noisy sign.
\end{lemma}

\begin{proof}
Condition on $C$ and write $a=\E[U\mid C]$ and $b=\mathrm{Cov}(F,U\mid C)$. For any binary observation $Y$, the conditional mean $\E[F\mid C,Y]$ is affine in $Y$, and its variance is $\mathrm{Cov}(F,Y\mid C)^2/\mathrm{Var}(Y\mid C)$. For the noisy sign this equals $\zeta^2b^2/(1-\zeta^2a^2)$. For the erasure observation the increase is $p$ times the corresponding quantity for $U$ itself, that is $pb^2/(1-a^2)$. Since $1-pa^2\ge1-a^2$, the erasure increase is at least the noisy one; both vanish when $|a|=1$. Averaging over $C$ gives the claim, since the expected squared posterior mean equals $\E[F\mid C]^2$ plus the conditional variance just computed.
\end{proof}

\begin{lemma}[Rank and nullity]\label{lem:rank}
Let $H\le\Fq^n$ be a linear code, let $R\subseteq[n]$ contain each coordinate independently with probability $p$, and let $d(R)$ be the rank of the restriction map $H\to\Fq^R$. Then
\begin{equation}
\E\,2^{d(R)}\cdot\E\,2^{|R|-d(R)}\le\E\,2^{|R|}=(1+p)^n,\qquad \E\,2^{|R|-d(R)}=A_{H^\perp}(p).
\end{equation}
\end{lemma}

\begin{proof}
Adding a coordinate to $R$ raises the rank by zero or one, and therefore raises $|R|-d(R)$ by one or zero. Both $d(R)$ and $|R|-d(R)$ are nondecreasing in $R$, and Harris's inequality for increasing functions of independent bits~\cite{Harris60,FKG71} gives the first claim. For the second, the annihilator of the image of $H$ in $\Fq^R$ consists of the vectors of $H^\perp$ supported in $R$, and it has dimension $|R|-d(R)$. Hence $2^{|R|-d(R)}=\#\{v\in H^\perp:\mathrm{supp}\,v\subseteq R\}$, whose expectation is $\sum_{v\in H^\perp}p^{|v|}=A_{H^\perp}(p)$.
\end{proof}

\begin{theorem}[Collision covariance]\label{thm:collision}
For every $\theta>0$ and every binary linear code $V$, inequality~\eqref{eq:H} holds. For $0<\zeta<1$ equality holds if and only if $V$ is spanned by coordinate vectors.
\end{theorem}

\begin{proof}
Put $H=V^\perp$, $p=\zeta^2$, and write $u_s=\tilde\mu_s$ for the classes $s$, which are the cosets of $H$. By Proposition~\ref{prop:harmonic}, inequality~\eqref{eq:H} reads
\begin{equation}\label{eq:R1}
\sum_su_sr_s\le\frac{\sum_zP_\theta(z)^2}{\sum_su_s^2}=\frac{(1+p)^n}{|H|\,A_V(p)} .
\end{equation}
Indeed the numerator equals $2^{-n}(1+p)^n$, and the denominator is the probability that the sum of two independent draws from $P_\theta$, which has sign mean $p$, lies in $H$; by the character expansion of the indicator of $H$ it equals $2^{-\dim V}A_V(p)$.

Let $X$ be uniform on $H$, independent of $Z\sim P_\theta$, and observe $Y=X+Z$. Given $Y=y$, the posterior on $X$ is the noise law restricted to the coset $y+H$, transported to $H$. The sum of its squared masses is $r_s$ for the class $s$ of $y$, which has probability $u_s$. The left side of~\eqref{eq:R1} is therefore the expected posterior collision probability $\E\sum_x\Pr(X=x\mid Y)^2$. Apply Lemma~\ref{lem:erasure} to $F=\mathbf 1\{X=x\}$, sum over $x$, and replace the coordinates one at a time. The left side of~\eqref{eq:R1} is at most the expected posterior collision probability when each coordinate of $X$ is revealed independently with probability $p$. Given the revealed set $R$ and the revealed values, the posterior is uniform on a fibre of size $|H|2^{-d(R)}$, and its collision probability is $2^{d(R)}/|H|$. Lemma~\ref{lem:rank} gives $\E\,2^{d(R)}\le(1+p)^n/A_V(p)$, which proves~\eqref{eq:R1}.

For coordinate codes the class laws factor over coordinates, and a one-coordinate computation gives equality: the identity $\frac{1-\pi}{1+\zeta}+\frac\pi{1-\zeta}=\frac1{1+\zeta^2}$ holds because $1-\pi=\frac{(1+\zeta)^2}{2(1+\zeta^2)}$. If $H$ is not a coordinate code, some nonzero column of a generator matrix of $H$ lies in the span of the other columns. Condition on whether that coordinate is revealed. Its inclusion raises the rank when no other coordinate is revealed, and raises the nullity when all others are; both events have positive probability. The two conditional expectations in the proof of Lemma~\ref{lem:rank} therefore increase strictly in that coordinate, and the covariance is strictly positive.
\end{proof}

\begin{corollary}[Classical duality inequality]\label{cor:dualproved}
For every binary linear code $V$, $\Rq(V)\ge\ln A_V(\Rbs)$. If $2\sqrt{\pi(1-\pi)}\le\sqrt2-1$, then $\Eq(V)\le\ln A_V(\Rb)\le\Rq(V)$, and~\eqref{eq:dualineq} holds.
\end{corollary}

\begin{proof}
Combine Theorem~\ref{thm:collision} with Proposition~\ref{prop:harmonic} and Theorem~\ref{thm:sandwich}.
\end{proof}

Below the threshold of Corollary~\ref{cor:dualproved} the weaker bound $\Rq(V)\ge\ln A_V(\Rb)$ already suffices, since $\Rb\le\Rbs$ there.

\begin{theorem}[CSS codes]\label{thm:cssproved}
Let $q_c=\frac34\big(1-\sqrt{2\sqrt2-2}\big)=0.0673652\ldots$. For every $q\in[0,q_c]$, every block length and every CSS stabilizer group, the code state $\Pi_S/2^k$ satisfies $D_E\le D_B$.
\end{theorem}

\begin{proof}
The condition $2\sqrt{\pi(1-\pi)}\le\sqrt2-1$ with $\pi=2q/3$ is equivalent to $q\le q_c$. Apply Corollary~\ref{cor:dualproved} to $S_X$ and $S_Z$ and conclude with Proposition~\ref{prop:css}. At $q=0$ the claim is immediate.
\end{proof}

\subsection{All stabilizer codes}

The same two ideas apply to an arbitrary stabilizer group once the Pauli error is represented through binary variables.

\begin{theorem}[Stabilizer codes]\label{thm:allstab}
For every $q\in\big[0,(2-\sqrt3)/4\big]$, every block length and every stabilizer group $S$, the code state $\Pi_S/2^k$ satisfies $D_E\le D_B$. Here $(2-\sqrt3)/4=0.0669872\ldots$.
\end{theorem}

\begin{proof}
Let $G=\Fq^{2n}$ with the symplectic form, $H=S^\perp$ and $m=\dim S$, and let $P$ be the product Pauli law. Write $Q(e)\propto\sqrt{P(e)}$. Under $Q$ each nontrivial local character $e\mapsto(-1)^{\langle e,\sigma\rangle}$ has mean
\begin{equation}
z=\frac{\sqrt{1-q}-\sqrt{q/3}}{\sqrt{1-q}+3\sqrt{q/3}},\qquad z^2=\frac{1-\beta}{1+3\beta}.
\end{equation}
For the cosets $s$ of $H$, which are the syndrome classes, write $\mu_s=P(s)$ and $u_s=Q(s)$.

\emph{Receiver.} The Donsker--Varadhan form of the variational formula with test function $\ln(2^mu_s)$, followed by Jensen's inequality, gives
\begin{equation}
D_B=D(\mu\|\Unif)\ge\sum_s\mu_s\ln(2^mu_s)\ge-\ln\Big(2^{-m}\sum_s\mu_s/u_s\Big).
\end{equation}

\emph{Collision.} Let $X$ be uniform on $H$ and observe $Y=X+Z$ with $Z\sim Q$. Since $Q^2\propto P$ and $\sum_eQ(e)^2=\big((1+3z^2)/4\big)^n$, the expected posterior collision probability is
\begin{equation}
C=\sum_s\frac{\sum_{e\in s}Q(e)^2}{u_s}=\Big(\frac{1+3z^2}4\Big)^n\sum_s\frac{\mu_s}{u_s}.
\end{equation}

\emph{A binary lift.} Let $L:\Fq^{3n}\to G$ map three bits per site to the product $X^{x_1}Y^{x_2}Z^{x_3}$ modulo phase; its kernel is spanned by the vectors $(1,1,1)$ on single sites. Draw $X'$ uniformly from $L^{-1}H$, put $X=LX'$, and add to $X'$ independent binary noise of sign mean $\sqrt z$ to obtain $Y'$. Each nontrivial local character of $G$ pulls back under $L$ to a character of weight two, which has mean $z$ under the lifted noise; consequently $LY'$ has the law of $X+Z$ given $X$. Since $LY'$ is a function of $Y'$, conditioning on $Y'$ can only raise the expected posterior collision probability of $X$. Lemma~\ref{lem:erasure}, applied to $F=\mathbf 1\{LX'=x\}$ with each lifted bit revealed independently with probability $z$, raises it further.

\emph{Counting.} At one site, a single revealed bit carries no information on $X$, because the uniform kernel bit masks it. Two revealed bits reveal one local character, and three reveal the local Pauli operator. Let $M$ be the direct sum of the local groups of revealed characters, which grows with the revealed set. The posterior on $H$ is uniform on an affine fibre of codimension $d=\dim M-\dim(M\cap S)$, because two characters restrict to the same function on $H$ exactly when they differ by an element of $S$. Both $d$ and $\dim(M\cap S)$ are nondecreasing in the revealed set, and Harris's inequality gives
\begin{equation}
|H|\,C\le\E\,2^d\le\frac{\E|M|}{\E|M\cap S|}=\frac{(1+3z^2)^n}{A_S(z^2)},
\end{equation}
because a given nonzero local character lies in $M$ with probability $z^2$, and a site contributes $\E|M_i|=1+3z^2$. With $|H|=4^n2^{-m}$ this reads $\sum_s\mu_s/u_s\le2^m/A_S(z^2)$, and therefore $D_B\ge\ln A_S(z^2)$.

\emph{Conclusion.} Lemma~\ref{lem:envZ} gives $D_E\le\ln A_S(\beta)$. The condition $\beta\le z^2$ is equivalent to $(3\beta-1)(\beta+1)\le0$, that is, to $\beta\le1/3$, and $\beta=1/3$ exactly at $q=(2-\sqrt3)/4$. At $q=0$ the claim is immediate.
\end{proof}

Theorem~\ref{thm:allstab} concerns the maximally mixed state of each code. General logical states on a stabilizer code are outside its scope, and Proposition~\ref{prop:rare} below shows that the R\'enyi-type estimate of the environment used here can lose a linear amount on inputs that are not code states. For CSS codes the threshold of Theorem~\ref{thm:cssproved} is slightly larger, $q_c>(2-\sqrt3)/4$.

\subsection{A step-by-step route and its limits}

A second approach adds the checks of $V$ one at a time and compares the receiver gain of each step with the corresponding factor of the weight enumerator. We first show how Griffiths' correlation inequalities control the enumerator factor, and that the resulting sharpened receiver statement fails uniformly. We then determine the exact range of the step inequality itself: it holds for every code precisely when $q\le q_c$, and its proof gives a second route to Theorems~\ref{thm:collision} and~\ref{thm:allstab}.

Let $b_s$ be the conditional sign mean of $\langle e,g\rangle$ given the syndrome $s$ of the earlier checks, which span $V$, and for $g\notin V$ and $x\in[0,1]$ put $\rho(x)=A_{g+V}(x)/A_V(x)$. By the chain rule, $\Rq(V)=\sum_j\E_{\mu_{j-1}}f(b_s)$, and $\ln A_V(\Rb)$ telescopes into $\sum_j\ln(1+\rho_j(\Rb))$. By Lemma~\ref{lem:renyiclassical}, the classical comparison would follow if every step satisfied
\begin{equation}\label{eq:klstep}
\E_{\mu}\,f(b_s)\;\ge\;\ln\big(1+\rho(\Rb)\big).
\end{equation}

\begin{lemma}[Spin representation and monotonicity]\label{lem:gks}
Let $y\in\Fq^n$ have independent entries with $\Pr(y_i=1)=\frac{1-x}2$. Then $\rho(x)=\E\big[(-1)^{\langle y,g\rangle}\,\big|\,y\in V^\perp\big]$, and in particular $\rho(\lambda)=b_0$, the sign mean at the zero syndrome. The function $\rho$ is nondecreasing on $[0,1]$.
\end{lemma}

\begin{proof}
Since $\E(-1)^{\langle y,u\rangle}=x^{|u|}$, Poisson summation over $V^\perp$ gives $\sum_{y\in V^\perp}\Pr(y)(-1)^{\langle y,g\rangle}=2^{-\dim V}A_{g+V}(x)$ and $\Pr(y\in V^\perp)=2^{-\dim V}A_V(x)$. At $x=\lambda$ the vector $y$ has the law of $e$, and $y\in V^\perp$ is the zero syndrome. For monotonicity on $(0,1)$, put $\sigma_i=(-1)^{y_i}$ and $\sigma_A=\prod_{i\in A}\sigma_i$. The conditional law is proportional to $\prod_ie^{\omega\sigma_i}\prod_k\frac{1+\sigma_{A_k}}2$, where $\tanh\omega=x$ and the sets $A_k$ are the supports of the rows of a generator matrix of $V$. Each factor $\frac{1+\sigma_A}2$ is the limit as $J\to\infty$ of $e^{J(\sigma_A-1)}$, and the weight is therefore a limit of ferromagnetic Ising weights with many-body couplings. By the second Griffiths inequality in the form of Kelly--Sherman and Ginibre~\cite{Griffiths67,KellySherman68,Ginibre70}, $\partial_\omega\E\sigma_g=\sum_i\mathrm{Cov}(\sigma_g,\sigma_i)\ge0$. The endpoints follow by continuity.
\end{proof}

\begin{lemma}[Replica inequality]\label{lem:replica}
For every integer $t\ge1$ and every $x\in[0,1]$, $\rho(x^t)\le\rho(x)^t$.
\end{lemma}

\begin{proof}
For $x\in(0,1)$, let $\sigma^{(1)},\dots,\sigma^{(t)}$ be independent copies of the conditioned spins of Lemma~\ref{lem:gks} at parameter $x$, and let $\tau_i=\prod_k\sigma^{(k)}_i$. Then $\E\,\tau_g=\rho(x)^t$. Without conditioning, the $\tau_i$ are independent with mean $x^t$. Let $C$ be the constraint event. Conditioning all copies on $C$ reweights the law of $\tau$ by $f_t(\tau)=\Pr(\text{all copies satisfy }C\mid\tau)$, which vanishes unless $\tau\in C$. Hence
\begin{equation}
\rho(x)^t=\frac{\E_{x^t}[\tau_gf_t(\tau)\mid C]}{\E_{x^t}[f_t(\tau)\mid C]},
\end{equation}
where $\E_{x^t}[\,\cdot\mid C]$ is the conditioned measure of Lemma~\ref{lem:gks} at parameter $x^t$. Expanding each constraint indicator as $\frac{1+\sigma_A}2$ writes $f_t$ as a sum, with positive coefficients, of conditional moments $\E[\prod_k\sigma^{(k)}_{B_k}\mid\tau]$. Given $\tau$ the sites are independent. A direct computation gives, for a site at which exactly $k$ of the $t$ copies appear,
\begin{equation}
\E\Big[\prod_{\text{$k$ copies}}\sigma_i\,\Big|\,\tau_i\Big]=\frac{x^k(1-x^{2(t-k)})}{1-x^{2t}}+\frac{x^{t-k}(1-x^{2k})}{1-x^{2t}}\,\tau_i .
\end{equation}
Both coefficients are nonnegative, and $f_t$ is therefore a combination of monomials $\tau_B$ with nonnegative coefficients. The second Griffiths inequality for the conditioned measure at parameter $x^t$ gives $\E[\tau_g\tau_B\mid C]\ge\E[\tau_g\mid C]\,\E[\tau_B\mid C]$ for every $B$. Summing yields $\rho(x)^t\ge\E_{x^t}[\tau_g\mid C]=\rho(x^t)$. The endpoints $x\in\{0,1\}$ follow by continuity.
\end{proof}

\begin{lemma}[Dual deficit]\label{lem:dualdeficit}
Let $W=V^\perp\cap g^\perp$, let $\bar g\in V^\perp$ satisfy $\langle\bar g,g\rangle=1$, and let $\rho'$ be the ratio defined from the pair $(W,\bar g)$. For $x\in(0,1)$, $\frac{1-\rho(x)}{1+\rho(x)}=\rho'(x^*)$.
\end{lemma}

\begin{proof}
By the MacWilliams identity, $A_{g+V}(x)$ and $A_V(x)$ are proportional, with the same constant, to $\sum_{y\in V^\perp}(-1)^{\langle y,g\rangle}(x^*)^{|y|}$ and $\sum_{y\in V^\perp}(x^*)^{|y|}$. Splitting $V^\perp=W\cup(\bar g+W)$ gives $\rho=\frac{A_W(x^*)-A_{\bar g+W}(x^*)}{A_W(x^*)+A_{\bar g+W}(x^*)}$, which is the claim.
\end{proof}

\begin{corollary}[Control of the environment step]\label{cor:Phi}
Assume $0<\Rb\le\lambda<1$, and let $t=\lfloor\ln\Rb/\ln\lambda\rfloor$ and $T=\lfloor\ln\lambda^*/\ln\Rbs\rfloor$, which are then positive integers. Then
\begin{equation}
\rho(\Rb)\le\Psi(b_0):=\min\Big\{b_0^{\,t},\ \frac{1-\delta^{1/T}}{1+\delta^{1/T}}\Big\},\qquad\delta=\frac{1-b_0}{1+b_0}.
\end{equation}
At $q=0.01$ one has $t=135$ and $T=15$.
\end{corollary}

\begin{proof}
Since $\Rb\le\lambda^t$, Lemmas~\ref{lem:gks} and~\ref{lem:replica} give $\rho(\Rb)\le\rho(\lambda^t)\le\rho(\lambda)^t=b_0^t$. For the second bound, note that $x\mapsto x^*$ is decreasing and $\lambda^*\le(\Rbs)^T$. Lemmas~\ref{lem:gks} and~\ref{lem:replica}, applied to $\rho'$, give $\rho'(\lambda^*)\le\rho'((\Rbs)^T)\le\rho'(\Rbs)^T$. By Lemma~\ref{lem:dualdeficit} this reads $\delta\le\big(\frac{1-\rho(\Rb)}{1+\rho(\Rb)}\big)^T$, and solving for $\rho(\Rb)$ gives the bound.
\end{proof}

At positive noise every error pattern has positive probability, and $g\notin V$ forces $b_0<1$. Corollary~\ref{cor:Phi} would reduce~\eqref{eq:klstep} to the receiver inequality $\E_\mu f(b_s)\ge\ln(1+\Psi(b_0))$. For a fixed pair $(V,g)$ this inequality does hold at sufficiently small $q$: the zero-syndrome odds satisfy $\pi^n\le\delta\le1$, and as $\pi\to0$ one has $T\sim|\ln\pi|/(4\sqrt\pi)$, whence $\delta^{1/T}\to1$ and $\Psi\to0$, while the left side tends to $\ln2$. A threshold that depends on the code is useless for Conjecture~\ref{conj:main}, however, and the next proposition shows that no uniform threshold exists.

\begin{proposition}[The sharpened receiver step fails uniformly]\label{prop:Zfalse}
For every sufficiently small $q>0$ there are pairs $(V,g)$ with $g\notin V$ for which $\E_\mu f(b_s)\to0$ while $\ln(1+\Psi(b_0))\to\ln2$. At $q=0.01$ the pair below with $r=2$ and $M=150$ gives $\E_\mu f(b_s)=0.08836\ldots<0.14957\ldots=\ln(1+\Psi(b_0))$.
\end{proposition}

\begin{proof}
Write $p=\pi$, $a=p/(1-p)$ and $b=2\sqrt{p(1-p)}$, and take $q$ small enough that $0<a<b<1$. Let $r$ be even, let $V$ be the direct sum of $M$ copies of the even-weight code of length $r$, and let $g=e_1\oplus\dots\oplus e_1$. The dual of the even-weight code is the repetition code, and a block syndrome identifies the pair $\{x,\bar x\}$. At the zero syndrome the conditional sign mean of the first bit of a block is $(1-a^r)/(1+a^r)$; a pair with $|x|=r/2$ gives sign mean zero. Conditioning preserves independence across blocks, and the parity $\langle e,g\rangle$ therefore satisfies
\begin{equation}
b_0=\Big(\frac{1-a^r}{1+a^r}\Big)^M,\qquad\E_\mu f(b_s)\le(\ln2)\,(1-u_r)^M,\qquad u_r=\binom r{r/2}[p(1-p)]^{r/2}\ge\frac{b^r}{r+1}.
\end{equation}
Choose $M=\lceil(ab)^{-r/2}\rceil$. Then $Ma^r\to0$ and $Mu_r\to\infty$ as $r\to\infty$, whence $b_0\to1$, both branches of $\Psi$ tend to one, and the two limits follow. For $r=2$ and $M=150$ at $q=0.01$, where $p=1/150$, a nonzero block syndrome kills the sign mean. With $C=(1-p)^2+p^2=11101/11250$ and $d=(1-2p)/C=11100/11101$, one has $b_0=d^{150}$ and $\E_\mu f(b_s)=C^{150}f(b_0)$. The two branches of $\Psi(b_0)$ are $0.16134\ldots$ and $0.16505\ldots$.
\end{proof}

Proposition~\ref{prop:Zfalse} concerns the replacement of $\rho(\Rb)$ by $\Psi(b_0)$. It does not refute the step inequality~\eqref{eq:klstep} itself, whose right side in this example is $\ln\big(1+(2b/(1+b^2))^{150}\big)\approx1.52\times10^{-75}$; Theorem~\ref{thm:steprange} below shows that~\eqref{eq:klstep} holds for every code when $q\le q_c$. It also shows that the factor by which the receiver gain exceeded $\ln(1+\Psi(b_0))$ in our random samples is not universal: for the even-weight code of length ten and $g=e_1$ at $q=0.01$, one has $\delta=149^{-10}$, and even the trivial bound $\ln2$ on the receiver gain is less than $1.054$ times $\ln(1+\Psi(b_0))$. In such examples $b_0$ is within $10^{-21}$ of one and rounds to one in double precision, which is why a floating-point test can misreport them as cases with $b_0=1$.

\subsection{The exact range of the step inequality}

The step inequality~\eqref{eq:klstep} follows from an entropy inequality for two nested quotients, which holds for binary codes and for Pauli groups alike. Let $A=\Fq$ or $A=\Fq^2$, with $d=|A|$, let $G=A^n$, and let $P=p^{\otimes n}$ with $p=\lambda\delta_0+(1-\lambda)\Unif_A$ and $0<\lambda<1$. Put $b=\sum_z\sqrt{p(z)p(z+v)}$ for any $v\ne0$, which does not depend on $v$; in the binary case $b=\Rb$, and in the Pauli case, with $p=(1-q,\frac q3,\frac q3,\frac q3)$ and $\lambda=1-\frac43q$, one has $b=\beta$. For $E\sim P$ and an additive subgroup $H\le G$ write $T(H)=H(E\bmod H)$, and let $A_H(b)=\sum_{u\in H}b^{\wt(u)}$, where $\wt$ counts the sites at which $u$ is nonzero.

\begin{lemma}[Entropy of nested quotients]\label{lem:nested}
For all additive subgroups $H\le K\le G$,
\begin{equation}\label{eq:nested}
T(H)-T(K)\le\ln\frac{A_K(b)}{A_H(b)}.
\end{equation}
\end{lemma}

\begin{proof}
On the cosets $c$ of $H$ define $r(c)=A_H(b)^{-1}\big(\sum_{x\in c}\sqrt{P(x)}\big)^2=A_H(b)^{-1}\sum_{u\in H}\sum_{x\in c}\sqrt{P(x)P(x+u)}$. Since the overlap of $P$ with its translate by $u$ is $b^{\wt(u)}$, $r$ is a probability law. It is the law of $X+N$, where $X=E\bmod H$ and $N$ is independent noise on $G/H$. Indeed, put $a=(1-\lambda)/d$. For $v\ne0$ the law $L_v(z)=\sqrt{p(z)p(z+v)}/b$ satisfies $L_v\ge a$, because $p\ge a$ and $b\le1$; hence $k_v=(L_v-a)/\lambda$ is a probability law, and $L_v=p*k_v$. Put $L_0=p$ and $k_0=\delta_0$. Drawing $u\in H$ with probability $b^{\wt(u)}/A_H(b)$ and then independent site noises with laws $k_{u_i}$, reduced modulo $H$, reproduces $r$.

Let $Y=X+N$, and let $\bar X$ and $\bar Y$ be the images in $G/K$. Since $N$ is independent of $X$ and the map $X\mapsto Y$ is a bijection for fixed $N$,
\begin{equation}
T(H)-T(K)=H(X\mid\bar X)=H(Y\mid\bar Y,N)\le H(Y\mid\bar Y).
\end{equation}
The order-one-half R\'enyi bound on each fibre and Jensen's inequality, as in Lemma~\ref{lem:envZ}, give $H(Y\mid\bar Y)\le\ln\sum_{t\in G/K}\big(\sum_{c\subseteq t}\sqrt{r(c)}\big)^2$. Regrouping the square roots over each coset $t$ of $K$ turns the right side into $\ln\big(A_K(b)/A_H(b)\big)$.
\end{proof}

\begin{theorem}[Exact range of the receiver step]\label{thm:steprange}
Let $0\le q<3/4$. Inequality~\eqref{eq:klstep} holds for every block length, every binary code $V$ and every $g\notin V$ if and only if $q\le q_c$. More generally, let $D$ be a check space, binary with the ordinary pairing or Pauli with the symplectic pairing, let $D'=D+\langle g\rangle$ with $g\notin D$, and put $b^\star=(1-b)/(1+(d-1)b)$. The receiver information gained by the new check satisfies
\begin{equation}\label{eq:steprange}
\Delta R\ge\ln\frac{A_{D'}(b^\star)}{A_D(b^\star)}.
\end{equation}
Summing~\eqref{eq:steprange} over the checks gives $\Rq(V)\ge\ln A_V(\Rbs)$ for binary codes and $D_B\ge\ln A_S(z^2)$ for stabilizer groups, and Lemma~\ref{lem:nested} with $H=0$ and $K=S$ gives $D_E\le\ln A_S(\beta)$. This yields second proofs of Corollary~\ref{cor:dualproved} and Theorem~\ref{thm:allstab}.
\end{theorem}

\begin{proof}
Expanding the indicator of $D^\perp$ in characters gives the MacWilliams relation $A_{D^\perp}(b)=(1+(d-1)b)^n|D|^{-1}A_D(b^\star)$. The syndrome of $D$ is $E\bmod D^\perp$, and the receiver information of the checks in $D$ is $\ln|D|-T(D^\perp)$. Lemma~\ref{lem:nested} with $H=(D')^\perp$ and $K=D^\perp$, together with $|D'|=2|D|$, gives
\begin{equation}
\Delta R=\ln2-\big[T(H)-T(K)\big]\ge\ln2-\ln\frac{A_{D^\perp}(b)}{A_{D'^\perp}(b)}=\ln\frac{A_{D'}(b^\star)}{A_D(b^\star)},
\end{equation}
which is~\eqref{eq:steprange} for $0<q<3/4$. In the binary case $b^\star=\Rbs$, $\Delta R=\E_\mu f(b_s)$ by the chain rule, and $A_{D'}/A_D=1+\rho(\Rbs)$. For $q\le q_c$ one has $\Rb\le\Rbs$, and Lemma~\ref{lem:gks} gives $\rho(\Rbs)\ge\rho(\Rb)$, which proves~\eqref{eq:klstep}. At $q=0$ both sides of~\eqref{eq:klstep} vanish when $g\notin V$. In the Pauli case $b^\star=(1-\beta)/(1+3\beta)=z^2$.

For the converse let $q_c<q<3/4$. Then $b=\Rb$ satisfies $b>\Rbs>0$. Take $V$ and $g$ as in the proof of Proposition~\ref{prop:Zfalse}, with $M=\lceil(b\Rbs)^{-r/2}\rceil$. The odd and even parts of the enumerator of an even-weight block give
\begin{equation}
\rho(\Rb)=\Big(\frac{1-(\Rbs)^r}{1+(\Rbs)^r}\Big)^M\longrightarrow1,\qquad\E_\mu f(b_s)\le(\ln2)\exp\Big(-\frac{Mb^r}{r+1}\Big)\longrightarrow0
\end{equation}
as $r\to\infty$, since $M(\Rbs)^r\to0$ and $Mb^r/(r+1)\to\infty$. Inequality~\eqref{eq:klstep} therefore fails for large $r$.
\end{proof}

Theorem~\ref{thm:steprange} locates the threshold $q_c$ precisely, but only for the sufficient test~\eqref{eq:klstep}. The classical comparison $\Eq(V)\le\Rq(V)$, and the CSS statement it implies, may hold at larger noise.

\section{General inputs}\label{sec:general}

We now leave stabilizer inputs. The first lemma handles inputs whose receiver output is spectrally close to flat, by integrating the curvature along the segment that joins the input to the maximally mixed state.

\begin{lemma}[Flat output]\label{lem:flat}
Let $\rho_t=(1-t)I/2^n+t\rho$ and let $g_E,g_B$ be the curvatures at $t=0$. Then $D_E\le g_E$. If $\lambda_{\max}\big(\Dq^{\otimes n}(\rho)\big)\le C/2^n$, then $D_B\ge\kappa(C)\,g_B$ with $\kappa(C)=\frac{C\ln C-C+1}{(C-1)^2}$ for $C>1$ and $\kappa(1)=\frac12$. Let $r_*(q)=\sup_{w\ge1}h_E(w)/\lambda^{2w}\in(0,\infty]$; it is finite for $q\le q_b$ and infinite for $q_b<q<1/4$ by Theorem~\ref{thm:ceiling}. Then $g_E\le r_*\,g_B$, and the input does not beat hashing when $\kappa(C)\ge r_*$. At $q=0.01$ the weights $w\ge2$ contribute at most $(\beta/\lambda^2)^2<0.015592$, the supremum is attained at $w=1$ with $r_*=h_E(1)/\lambda^2=0.0459708344\ldots$, and the condition holds for all $C\le C_{\max}=74.2161$, where $\kappa(C_{\max})-r_*>2.04\times10^{-8}$.
\end{lemma}

\begin{proof}
Both divergences equal $\int_0^1(1-t)\,g_{X_t}(\dot X)\,dt$ along the segment. On the environment side $E_t\ge(1-t)\tau_E^{\otimes n}$, and the metric is decreasing in the operator order and homogeneous of degree $-1$; the integral is therefore at most $\int_0^1(1-t)g_E/(1-t)\,dt=g_E$. On the receiver side $B_t\le\big(1+t(C-1)\big)I/2^n$, which gives $D_B\ge g_B\int_0^1\frac{1-t}{1+t(C-1)}\,dt=\kappa(C)g_B$. The comparison of curvatures follows from Lemma~\ref{lem:walk}, because both Hessians are diagonal in the Pauli basis with entries $h_E(\wt s)$ and $\lambda^{2\wt s}$. At $q=0.01$, the walk formula gives $h_E(1)=\beta\big(\ell+2a\,g(\gamma)\big)=0.044753$, and for $w\ge2$ one has $h_E(w)/\lambda^{2w}\le(\beta/\lambda^2)^w\le(\beta/\lambda^2)^2=0.015591<h_E(1)/\lambda^2$. The constants were evaluated with forty digits.
\end{proof}

The next proposition shows that arbitrary inputs can be replaced by normalized projectors at sublinear cost.

\begin{proposition}[Reduction to projectors]\label{prop:proj}
Conjecture~\ref{conj:main} holds at $q$ provided $\sup_P\big[D_E-D_B\big](P/\mathrm{rank}\,P)=o(N)$, the supremum being over projectors on $N$ qubits. Projectors of rank at most $2^{N\hh}$ satisfy $D_E\le D_B$ because $\Ic\le S(\rho)$. At the fixed noise $q$, let $C>1$ satisfy $\kappa(C)\ge r_*(q)$; then every projector of rank at least $2^N/C$ satisfies $D_E\le D_B$, by unitality of the channel and Lemma~\ref{lem:flat}. The choice $C=C_{\max}=74.2161$ works at $q=0.01$, and by Lemma~\ref{lem:slack}(c) the conclusion for those projectors persists at every smaller $q$. No such statement holds independently of the noise: at $q=0.1892$ the five-qubit code after Theorem~\ref{thm:covering} has a projector of rank $2>2^5/C_{\max}$ and beats hashing. With $C=C_{\max}$, the remaining codimensions $c=\log_2(2^N/\mathrm{rank}\,P)$ lie in the window $\log_2C_{\max}<c<N\Hb(p)$, which at $q=0.01$ reads $6.21366\ldots<c<0.0966427\ldots N$.
\end{proposition}

\begin{proof}
Let $\rho$ have gain $\delta>0$. Group the eigenvectors of $\rho^{\otimes k}$ according to how often each eigenvector of $\rho$ occurs; within a group all eigenvalues coincide, and $\rho^{\otimes k}=\sum_T\alpha_TP_T$ with each $P_T$ a normalized projector and $\alpha$ a probability vector. Joint convexity gives $D_E(\sum_T\alpha_T\,\cdot)\le\sum_T\alpha_TD_E(\cdot)$, while $S(\sum_T\alpha_TB_T)\le\sum_T\alpha_TS(B_T)+H(\alpha)$ gives the reverse inequality for $D_B$ up to $H(\alpha)$. Since there are at most $(k+1)^{\mathrm{rank}\,\rho}$ groups, $k\delta\le\max_T\big[D_E-D_B\big](P_T)+\mathrm{rank}(\rho)\ln(k+1)$. The block length $n$ of $\rho$ stays fixed while $k$ grows, and the last term is $o(k)$.
\end{proof}

Projectors satisfy algebraic constraints that general states do not. Writing $\rho=P/r=2^{-n}\sum_sx_sP_s$ and $2^c=2^n/r$, the condition $\rho^2=\rho/r$ implies $\sum_sx_s^2=2^c$ and, after comparison of coefficients,
\begin{equation}
2^cx_u=\sum_{s:\,[P_s,P_u]=0}\epsilon(s,u)\,x_sx_{s+u},\qquad\epsilon(s,u)=\pm1,
\end{equation}
since terms in which $P_s$ anticommutes with $P_u$ occur in pairs with imaginary phases. The map $s\mapsto s+u$ permutes the commuting strings, and the Cauchy--Schwarz inequality yields the bound
\begin{equation}\label{eq:antimass}
\sum_{s:\,\{P_s,P_u\}=0}x_s^2\le2^c\big(1-|x_u|\big).
\end{equation}
A coefficient close to $\pm1$ therefore concentrates the projector in one eigenspace of $P_u$. It need not bring the projector close to the normalized projector onto that whole eigenspace, but the following lemma converts the concentration into exact symmetry at small cost.

\begin{lemma}[Pinching approximate stabilizers]\label{lem:pinch}
Let $\varepsilon=1-|x_u|$. Then $T(\rho,P_u\rho P_u)\le\sqrt{2\varepsilon}$. For any two states $\chi(\tfrac12\sigma_1,\tfrac12\sigma_2)\le T(\sigma_1,\sigma_2)$ in nats. Consequently $\mathrm{gain}(\rho)\le\mathrm{gain}\big(\tfrac12(\rho+P_u\rho P_u)\big)+\sqrt{2\varepsilon}$, and for commuting $u_1,\dots,u_g$,
\begin{equation}
\mathrm{gain}(\rho)\le\max_{\sigma:\,p_\sigma>0}\mathrm{gain}(\rho_\sigma)+\sum_i\Big[\sqrt{2\varepsilon_i}+h(\varepsilon_i/2)\Big],
\end{equation}
where the pinched state is $\sum_\sigma p_\sigma\rho_\sigma$ and each $\rho_\sigma$ is exactly stabilized, with signs $\sigma$, by $\langle u_i\rangle$.
\end{lemma}

\begin{proof}
The difference $\rho-P_u\rho P_u$ is twice the anticommuting part of $\rho$; its squared Hilbert--Schmidt norm is $4\cdot2^{-n}$ times the left side of~\eqref{eq:antimass} and its rank is at most $2r$, and $\|Y\|_1\le\sqrt{\mathrm{rank}\,Y}\,\|Y\|_2$ gives the first claim. For the second, let $m$ be the average, $\Delta=(\sigma_1-\sigma_2)/2$ and $K=m^{-1/2}\Delta m^{-1/2}$; then $-I\le K\le I$ and $D(\sigma_i\|m)\le\tilde D_2(\sigma_i\|m)=\ln(1+\tr K\Delta)\le\ln(1+T)\le T$. For the third, conjugation of the input by $P_u$ conjugates both outputs by unitaries that fix their references; with $\bar\rho$ the pinched state, $D_E(\rho)=D_E(\bar\rho)+\chi_E\le D_E(\bar\rho)+T(\rho,P_u\rho P_u)$ by the second claim and data processing, while convexity gives $D_B(\rho)\ge D_B(\bar\rho)$. In the sequential statement, pinching by one $u_i$ commutes with conjugation by the others, which keeps each trace distance below $\sqrt{2\varepsilon_i}$ by data processing. The sector label $\sigma$ need not have independent bits, even for independent checks: the normalized projector onto the span of $|00\rangle$ and $|11\rangle$ gives perfectly correlated signs for $Z_1$ and $Z_2$. The $i$-th bit takes its minority value with probability $\varepsilon_i/2$, and subadditivity gives $H(\sigma)\le\sum_ih(\varepsilon_i/2)$. Finally, joint convexity of $D_E$ and the bound $S(\sum_\sigma p_\sigma B_\sigma)\le\sum_\sigma p_\sigma S(B_\sigma)+H(\sigma)$ give $\mathrm{gain}(\sum_\sigma p_\sigma\rho_\sigma)\le\max_{p_\sigma>0}\mathrm{gain}(\rho_\sigma)+H(\sigma)$.
\end{proof}

When an input is exactly stabilized, its gain can be written in terms of the logical state and the logical channels conditioned on the syndrome.

\begin{proposition}[Logical peeling]\label{prop:logical}
Let $\rho$ be supported on the code space of a stabilizer group $\mathcal G$ with $K$ logical qubits, with logical state $\eta$, and write $\mathcal F=D_E-D_B$. Then
\begin{equation}
\mathcal F(\rho)-\mathcal F(\omega_{\mathcal G})=\sum_sp_s\Big[\Ic(\eta,\mathcal N_s)-\Ic(I/2^K,\mathcal N_s)\Big],
\end{equation}
where $\omega_{\mathcal G}$ is the maximally mixed code state and $\mathcal N_s$ is the logical Pauli channel conditioned on the syndrome $s$. For a product $\mathcal G=\bigoplus_i\mathcal G_i$ and logical Pauli coefficients $y_v$ of $\eta$, the environment part of the right side is at most $\ln\big(1+\sum_{v\ne0}y_v^2\prod_iB_i(v_i)\big)$, and the receiver part is at least $\sum_j\E_sf\big(\tr\,\eta\,\mathcal N_s(O_j)\big)$ for any independent commuting logical Pauli operators $O_1,\dots,O_l$. Independence cannot be dropped: on two qubits with trivial stabilizer, $\eta=|00\rangle\langle00|$ and the dependent triple $Z_1,Z_2,Z_1Z_2$, the bound would read $2f(\lambda)\ge2f(\lambda)+f(\lambda^2)$.
\end{proposition}

\begin{proof}
Given the syndrome, the receiver and receiver--reference states decompose into orthogonal blocks, and the syndrome entropy cancels from the coherent information. The environment bound applies the sandwiched R\'enyi-2 inequality to each $\mathcal N_s$, then Jensen's inequality over $s$; averaging the conditional Pauli overlaps $\sum_u\sqrt{p(u\mid s)p(u+v\mid s)}$ over $s$ and factoring the product law gives the block factors $B_i$. For the receiver bound, independent commuting logical Pauli operators are mapped by a logical Clifford unitary to $Z_1,\dots,Z_l$, which leaves the maximally mixed reference unchanged. Measuring them takes that reference to uniform independent signs, and data processing, superadditivity of $D(\cdot\|I/2^K)$ across tensor factors and the inequality $D(\sigma_j\|I/2)\ge f(|\langle Z_j\rangle|)$ conclude.
\end{proof}

Proposition~\ref{prop:logical} gives useful bounds when the logical input has structure. Extending it to arbitrary logical states would require a bound on the weighted differences of logical coherent informations, and this is as hard as the general problem: with the trivial stabilizer group every state is a logical state. For arbitrary projectors, however, the R\'enyi-2 estimate of the environment entropy can be far from the truth, and the following construction shows that the loss may grow linearly with the block length.

\begin{proposition}[A branch of small weight]\label{prop:rare}
Let $N=300m$ and divide the qubits into $m$ blocks of $300$, each split into three parity groups of $100$ qubits. Let $P_1$ be the projector onto the states in which, in every block, the majority of the three $Z$-parities equals $+1$; it has rank $2^{N-m}$. Let $m\ge2$, put $k=m+\lceil\log_2m\rceil-3$, which satisfies $k\le3(m-1)$, and let $P_2$ be the projector onto the states in which the three parities of the first block equal $-1$ and $k$ further qubits, outside the first block and in $k$ distinct parity groups, are fixed to $|0\rangle$; it has rank $2^{N-3-k}$ and is orthogonal to $P_1$. Let $\rho=(P_1+P_2)/\tr(P_1+P_2)$, which puts weight $\alpha=1/(1+2^{\lceil\log_2m\rceil})=\Theta(1/m)$ on the second branch. At $q=0.01$ and for large $m$,
\begin{equation}
D_E\le m\ln\Big(1+\tfrac{3\beta^{100}+\beta^{300}}4\Big)+O(1),\qquad D_B\le m\ln\Big(1+\tfrac{3\lambda^{200}+\lambda^{600}}4\Big)+O(1),
\end{equation}
where the two slopes are below $10^{-90}$ and equal to $0.0499948\ldots$, while the sandwiched R\'enyi-2 bound $\ln A(\beta)$, with $A(\beta)=\sum_sx_s^2\beta^{\wt s}$, satisfies
\begin{equation}
\ln A(\beta)=m\ln(1+\beta)+O(\ln m),\qquad\ln(1+\beta)=0.1147187\ldots
\end{equation}
The R\'enyi-2 bound therefore exceeds the true environment divergence, and the receiver divergence, by a linear amount.
\end{proposition}

\begin{proof}
On a block, $\mathrm{maj}(a,b,c)=\tfrac12(a+b+c-abc)$ shows that the normalized main-branch state has Pauli coefficients $1$ on the identity and $\pm\tfrac12$ on the three parity strings of weight $100$ and on their product of weight $300$. The main branch is a product over blocks, and its R\'enyi-2 quantities are $m\ln(1+(3\beta^{100}+\beta^{300})/4)$ for the environment and $m\ln(1+(3\lambda^{200}+\lambda^{600})/4)$ for the receiver; both bound the corresponding divergences. The second branch has divergences at most $N\Hn(p)$ and $N\ln2$, and joint convexity, together with $\alpha N=O(1)$, gives the two upper bounds. For the lower bound on $A$, the $Z$-strings supported on the $k$ fixed qubits have main-branch coefficient zero and second-branch coefficient of modulus one, and the identity contributes one, whence $A\ge1+\alpha^2\big[(1+\beta)^k-1\big]\ge\alpha^2(1+\beta)^k$. For the upper bound, the weighted triangle inequality gives $A\le\big((1-\alpha)\sqrt{A_{\rm main}}+\alpha\sqrt{A_{\rm small}}\big)^2$ with $A_{\rm main}=(1+(3\beta^{100}+\beta^{300})/4)^m$ and $A_{\rm small}=(1+\beta^{100})^3(1+\beta)^k$. Since $k=m+O(\ln m)$ and $\ln\alpha=O(\ln m)$, both bounds equal $m\ln(1+\beta)+O(\ln m)$.
\end{proof}

\section{Diagonal inputs}\label{sec:diag}

Inputs that are diagonal in the computational basis are immune to $Z$ errors, and both outputs then admit a description in terms of a classical receiver and a simple classical-quantum environment. Throughout this section $0<q<3/4$, which keeps the amplitudes below positive.

\begin{lemma}[Diagonal reduction]\label{lem:diagred}
Let $\rho=\sum_xP(x)|x\rangle\langle x|$ and let $U$ be the uniform distribution. Then $D_B=D\big(\mathcal V^{\otimes n}(P)\,\|\,\mathcal V^{\otimes n}(U)\big)$ with $\mathcal V$ the binary symmetric channel of flip probability $\pi=2q/3$, and $D_E=D\big(\mathcal W^{\otimes n}(P)\,\|\,\mathcal W^{\otimes n}(U)\big)$ with
\begin{equation}
\mathcal W(x)=\pi\,|r_x\rangle\langle r_x|\oplus(1-\pi)\,|\xi_x\rangle\langle\xi_x|,\qquad\langle r_0|r_1\rangle=0,\quad\langle\xi_0|\xi_1\rangle=c=\frac{1-4q/3}{1-2q/3}.
\end{equation}
\end{lemma}

\begin{proof}
On one site and a basis state $|x\rangle$, the vectors $\sqrt{p_e}P_e|x\rangle$ split according to whether $P_e$ flips the bit. The components $I$ and $Z$ give the vector $(\sqrt{1-q},(-1)^x\sqrt{q/3})$ of squared norm $1-\pi$, whose normalized overlap between $x=0$ and $x=1$ is $c$; the components $X$ and $Y$ give $\sqrt{q/3}\,(1,i(-1)^x)$, of squared norm $\pi$, and the two values of $x$ yield orthogonal vectors. Off-diagonal terms of the input vanish, and the single-site description extends by linearity and tensor products.
\end{proof}

The receiver channel is classical and acts site by site, which suggests replacing the environment channel by the receiver channel one site at a time.

\begin{theorem}[Hybrid identity]\label{thm:hybrid}
Let $C_k=(Y_{<k},Z_{>k})$ denote the outputs of the other sites under the hybrid channel $\mathcal V^{\otimes(k-1)}\otimes\,\cdot\,\otimes\mathcal W^{\otimes(n-k)}$, where $u$ is the uniform bit. Then
\begin{align}
D_B-D_E&=\sum_{k=1}^nG(\rho_{X_kC_k}),\\
G(\rho_{XC})&=D\big((\mathcal V\otimes\mathrm{id})\rho\,\|\,\mathcal V(u)\otimes\rho_C\big)-D\big((\mathcal W\otimes\mathrm{id})\rho\,\|\,\mathcal W(u)\otimes\rho_C\big).
\end{align}
\end{theorem}

\begin{proof}
Telescope over $k$ and use $D(\rho_{AC}\|\sigma_A\otimes\sigma_C)=D(\rho_A\|\sigma_A)+D(\rho_C\|\sigma_C)+I(A;C)$; the state of $C_k$ is the same in the two neighbouring hybrids.
\end{proof}

We write a classical-quantum state of a single site and its side information as $\rho_{XC}=|0\rangle\langle0|\otimes A+|1\rangle\langle1|\otimes B$, and put $R=A+B$, $D=A-B$ and $\Delta_{\mathcal W}=\tfrac12\big(\mathcal W(0)-\mathcal W(1)\big)$. The curvatures of the two terms of $G$ along the segment from $R/2\oplus R/2$ are governed by
\begin{equation}
Q_1=g_R(D),\qquad Q_2=g_{\mathcal W(u)\otimes R}(\Delta_{\mathcal W}\otimes D),
\end{equation}
with $g$ the Bogoliubov--Kubo--Mori metric of Section~\ref{sec:setup}. It would be enough to show $G\ge0$ for every classical-quantum state. That stronger statement is false.

\begin{proposition}[Failure of the single-letter strengthening]\label{prop:Gneg}
Let $0<q<3/4$, $R=\mathrm{diag}(1-r,r)$, $A=\tfrac12(R+\varepsilon\sigma^x)$ and $B=\tfrac12(R-\varepsilon\sigma^x)$, with $\sigma^x$ the Pauli matrix and $|\varepsilon|\le\sqrt{r(1-r)}$, which keeps both blocks positive. For all sufficiently small $r>0$ the curvature of $G$ at $\varepsilon=0$ is negative. At $q=0.01$, an evaluation with $260$ digits gives the limits $\lim_{\varepsilon\to0}G/\varepsilon^2=5.248$, $3.782$ and $-1.726$ for $r=2^{-20}$, $2^{-100}$ and $2^{-400}$.
\end{proposition}

\begin{proof}
The curvature of $G$ at $\varepsilon=0$ is proportional to $\lambda^2Q_1-Q_2$. Write $c_\pm=\tfrac{1\pm c}2$. In the eigenbasis of $R$, a coupled pair of eigenvalues with ratio $x$ contributes to the ratio $Q_2/Q_1$ the amount $\pi+(1-\pi)\,c_+c_-\,\frac{k(c_+,c_-x)+k(c_+x,c_-)}{k(1,x)}$, which tends to $\pi+(1-\pi)(c_++c_-)=1$ as $x\to\infty$. Since $\lambda^2<1$ for $q>0$, the curvature becomes negative once the skew of $R$ is large enough. At $q=0$ the assertion would be false.
\end{proof}

The side information that actually occurs in the hybrid is far from arbitrary, and near the uniform input it is harmless for every Fourier weight.

\begin{theorem}[Local positivity of hybrid terms]\label{thm:hybridlocal}
At the uniform input the curvature of the $k$-th hybrid term equals
\begin{equation}
\sum_{s\ni k}\hat P(s)^2\,\lambda^{2a(s)}\Big[\lambda^2h_E\big(b(s)\big)-h_E\big(b(s)+1\big)\Big],
\end{equation}
where $a(s)$ and $b(s)$ count the sites of $s$ before and after $k$. At $q=0.01$ one has $\sup_{b\ge0}h_E(b+1)/(\lambda^2h_E(b))<0.33916$, with $h_E(0)=1$, and every realizable hybrid term therefore has nonnegative curvature at the uniform input.
\end{theorem}

\begin{proof}
The classical receiver sites have an isotropic reference and contribute a factor $\lambda^2$ each; the environment sites after $k$ contribute through Lemma~\ref{lem:walk}. Write $h_E(b)=\beta^ba_b$ with $a_b=\E g(\gamma S_b)$. The function $g$ is even, decreasing in $|x|$, and has a positive Fourier transform, proportional to $\operatorname{sech}^2$. Hence $a_b=\frac1{2\pi}\int\hat g(k)\tilde\Omega(k)^b\,dk$ with $\tilde\Omega(k)=\ell+2a\cos(k\gamma)$, the characteristic function of one step of $\gamma S$. It differs from the function $\Omega$ used for $F(\gamma S/2)$ in the proof of Theorem~\ref{thm:rankone} only by the scale of its argument, and again $|\tilde\Omega|\le1$, which gives $a_{2j+2}\le a_{2j}$ and $a_{2j+1}\le a_{2j}$. For a lower bound, condition on $S_{2j}=s$: when $s\ne0$ the step toward zero does not decrease $g$, and when $s=0$ both nonzero steps give $g(\gamma)$. Consequently $a_{2j+1}\ge K\,a_{2j}$ with $K=\ell+(1-\ell)\min\{\tfrac12,g(\gamma)\}$. It follows that $a_{b+1}/a_b\le1$ for even $b$ and $a_{b+1}/a_b\le a_{b-1}/a_b\le1/K$ for odd $b$. At $q=0.01$ one has $\beta/\lambda^2=0.12487$ and $K=0.36816$, and $\beta/(\lambda^2K)=0.339158\ldots$
\end{proof}

Local positivity at the uniform input does not extend to all realizable side information; Proposition~\ref{prop:layers} below exhibits realizable states, far from uniform, on which a hybrid term is negative.

To pass from curvature to finite perturbations we integrate along the segment that joins the hybrid side state to an independent uniform bit. Write $D_{\mathcal V}$ and $D_{\mathcal W}$ for the two relative entropies in $G$; thus $G=D_{\mathcal V}-D_{\mathcal W}$.

\begin{lemma}[Integration bounds]\label{lem:integration}
The two terms of $G$ satisfy $D_{\mathcal V}\ge\frac{\lambda^2}2Q_1$ and $D_{\mathcal W}\le(\ln2)\,Q_2$.
\end{lemma}

\begin{proof}
On the receiver side the two blocks are $\tfrac12(R\pm t\lambda D)$, and $D_{\mathcal V}=\int_0^1(1-t)\,\partial_t^2D_{\mathcal V}(t)\,dt$. For each $s$ let $K_s=(R+s)^{-1/2}D(R+s)^{-1/2}$ with eigenvalues $k_{s,i}$. After rescaling the integration variable, each block contributes to $\partial_t^2D_{\mathcal V}$ the factor $\lambda^2/2$ times $\int_0^\infty\sum_ik_{s,i}^2/(1\pm t\lambda k_{s,i})^2\,ds$. The average of the two signs is at least $\int_0^\infty\sum_ik_{s,i}^2\,ds=Q_1$, whence $\partial_t^2D_{\mathcal V}\ge\lambda^2Q_1$, and integration against $1-t$ gives the first bound.

On the environment side, flipping the input bit exchanges $A$ and $B$ and acts on the environment as a unitary that fixes $\mathcal W(u)\otimes R$. Hence $D_{\mathcal W}$ equals the symmetrized endpoint divergence of $\sigma\pm\Delta$ with $\sigma=\mathcal W(u)\otimes R$ and $\Delta=\Delta_{\mathcal W}\otimes D$, where $-\sigma\le\Delta\le\sigma$. With $K_s=(\sigma+s)^{-1/2}\Delta(\sigma+s)^{-1/2}$ and the identity $\int_0^1(1-t)\frac{k^2}{(1+tk)^2}\,dt=k-\ln(1+k)$, the symmetrized divergence equals
\begin{equation}
-\frac12\int_0^\infty\ln\det(I-K_s^2)\,ds=\sum_{j\ge1}\frac{m_j}{2j},\qquad m_j=\int_0^\infty\tr K_s^{2j}\,ds.
\end{equation}
By Sylvester's law of inertia, the number of eigenvalues of $\pm K_s$ exceeding $v$ equals $n_+(\pm\Delta-v\sigma-vs)$, and $\int_0^\infty n_+(A-t)\,dt=\tr A_+$. These two facts give
\begin{equation}
m_j=2j\int_0^1u^{2j-2}H(u)\,du,\qquad H(u)=\tr(\Delta-u\sigma)_++\tr(-\Delta-u\sigma)_+.
\end{equation}
The function $H$ is convex, nonincreasing, and vanishes on $[1,\infty)$, and is therefore a positive mixture of hinges $(\alpha-u)_+$ with $\alpha\le1$. Each hinge contributes $m_j=\alpha^{2j}/(2j-1)\le\alpha^2/(2j-1)$, whence $m_j\le m_1/(2j-1)$ and $D_{\mathcal W}\le m_1\sum_j\frac1{2j(2j-1)}=(\ln2)\,Q_2$.
\end{proof}

\begin{theorem}[Reduction of the diagonal case]\label{thm:diagreduction}
Call a direction $D$ realizable if it arises from a hybrid term, possibly after conditioning on the earlier receiver outputs. Suppose that at some $q$ every realizable traceless direction satisfies $Q_2\le\vartheta Q_1$ with $\vartheta=\lambda^2/(2\ln2)$, and that the scalar direction does as well. Then $D_E\le D_B$ for every diagonal input and every $n$. At $q=0.01$ the threshold is $\vartheta=0.7022398\ldots$ and the scalar ratio equals $g_{\mathcal W(u)}(\Delta_{\mathcal W})=0.0448$.
\end{theorem}

\begin{proof}
Decompose $D=\alpha R+D_0$ with $\tr D_0=0$. The centered direction is again realizable up to a factor: writing $R=\sum_yp_y\sigma_y$ and $D=\sum_yp_yb_y\sigma_y$ in terms of the side outputs $\sigma_y$ and the conditional sign means $b_y$ of the input, and replacing $b_y$ by $(b_y-\alpha)/2\in[-1,1]$ at fixed $p_y$, realizes $D_0/2$ at the same $R$, and both curvatures are homogeneous of degree two in $D$. The cross terms vanish in both forms: on the receiver side $g_R(R,D_0)=\tr D_0$, and on the environment side homogeneity of degree $-1$ of the kernel reduces the cross term to $\tr D_0$ times a constant. Conditioning on the classical outputs of the earlier sites averages $G$ over realizable conditional backgrounds. Lemma~\ref{lem:integration} then gives $G\ge0$ for each term, and Theorem~\ref{thm:hybrid} concludes.
\end{proof}

The constant $\vartheta$ in Theorem~\ref{thm:diagreduction} is lowered by two separate losses: the factor $\lambda^2/2$ on the receiver side and the factor $\ln2$ on the environment side. Both losses can be avoided by working with divergences rather than curvatures, after a reduction that removes most of the side information.

\begin{lemma}[Flag decomposition]\label{lem:flag}
Write $|\xi_x\rangle=a_+|x\rangle+a_-|1-x\rangle$ with $a_\pm>0$, $2a_+a_-=c$ and $a_+^2-a_-^2=\bar c:=\sqrt{1-c^2}$, and let $\Xi$ denote the classical-quantum channel $x\mapsto|\xi_x\rangle\langle\xi_x|$. Up to an isometry, $\mathcal W(x)=\pi\,|x\rangle\langle x|\oplus(1-\pi)\,\Xi(x)$, where the two summands occupy orthogonal subspaces whose labels do not depend on $x$. In addition, $\Xi(u)=\tfrac12(I+c\,\sigma^x)$ and $\Xi(\delta)=\tfrac{\bar c}2\sigma^z$ for $u=\tfrac12(e_0+e_1)$ and $\delta=\tfrac12(e_0-e_1)$.
\end{lemma}

\begin{proof}
The vectors $|\xi_0\rangle,|\xi_1\rangle$ of Lemma~\ref{lem:diagred} have overlap $c$, and two pairs of unit vectors with equal real overlap are related by an isometry. The pair $a_+|x\rangle+a_-|1-x\rangle$ has overlap $2a_+a_-=c$. The orthogonal vectors $|r_0\rangle,|r_1\rangle$ are mapped to $|0\rangle,|1\rangle$. The two formulas follow from $(a_+I+a_-\sigma^x)\sigma^z(a_+I+a_-\sigma^x)=(a_+^2-a_-^2)\sigma^z$ and $(a_+I+a_-\sigma^x)^2=I+c\,\sigma^x$.
\end{proof}

We call a classical-quantum state \emph{realizable} if it has the form
\begin{equation}
\rho_{XC}=\sum_{x\in\{0,1\}}|x\rangle\langle x|\otimes\Xi^{\otimes m}\big(P(x,\cdot)\big)
\end{equation}
for some $m\ge0$ and some probability distribution $P$ on $\{0,1\}^{1+m}$, and we write $R=\rho_C$. For such a state put
\begin{equation}
D_{\rm full}(\rho)=D\big(\rho_{XC}\,\|\,u\otimes R\big),\qquad D_\Xi(\rho)=D\big((\Xi\otimes\mathrm{id})\rho_{XC}\,\|\,\Xi(u)\otimes R\big).
\end{equation}
Data processing gives $D_\Xi\le D_{\rm full}$. With $f$ as in Section~\ref{sec:setup}, define
\begin{equation}
\Gamma(q)=\frac{f(\lambda)}{\ln2},\qquad \eta_*(q)=\frac{\Gamma(q)-\pi}{1-\pi}.
\end{equation}
At $q=0.01$ one has $\Gamma=0.94222\ldots$ and $\eta_*=0.9418342\ldots$. Both tend to $1$ as $q\to0$.

\begin{theorem}[Divergence-level reduction for diagonal inputs]\label{thm:diagdiv}
Suppose that at some $q$ every realizable state satisfies $D_\Xi\le\eta_*(q)\,D_{\rm full}$. Then $D_E\le D_B$ at that $q$ for every diagonal input and every block length.
\end{theorem}

\begin{proof}
By Theorem~\ref{thm:hybrid} it suffices to show that every hybrid term is nonnegative. The side information of the $k$-th term consists of the classical receiver outputs on the earlier sites and the environment outputs on the later sites. By Lemma~\ref{lem:flag}, each later environment output consists of a classical flag that does not depend on the input, together with either the classical bit $x_j$ or the state $\Xi(x_j)$. Both relative entropies in $G$ use the true marginal of the side information as reference. They therefore split as averages over the values of all classical parts of the side information, namely the earlier receiver outputs, the flags and the revealed bits. After this conditioning, the joint law of $X_k$ and the remaining bits is an arbitrary distribution, and the remaining side information is a product of $\Xi$-outputs. Each conditional term is thus evaluated on a realizable state, and it suffices to prove $G\ge0$ on realizable states.

The site-$k$ environment also carries an independent flag. Using the notation of Lemma~\ref{lem:integration},
\begin{equation}
D_{\mathcal W}=\pi\,D_{\rm full}+(1-\pi)\,D_\Xi,\qquad D_{\mathcal V}=F(\lambda),\qquad D_{\rm full}=F(1),
\end{equation}
where $F(t)=\tfrac12\big[D(R+tD\,\|\,R)+D(R-tD\,\|\,R)\big]$ with $D=A-B$ satisfying $-R\le D\le R$. Here, for positive operators that need not have unit trace, $D(X\|Y)=\tr X(\ln X-\ln Y)$ on the common support; the linear trace terms cancel between the two signs. The proof of Lemma~\ref{lem:integration} represents the function $H$ belonging to the pair $(R,D)$ as a positive mixture of hinges $(\alpha-u)_+$ with $\alpha\in(0,1]$, with mixing measure $\nu$. The function belonging to $(R,tD)$ is $tH(u/t)$, the same mixture of hinges $(t\alpha-u)_+$. Summing the moment series term by term gives
\begin{equation}
F(t)=\int_{(0,1]}f(t\alpha)\,d\nu(\alpha).
\end{equation}
For $\alpha\in(0,1]$ the ratio $f(\lambda\alpha)/f(\alpha)$ is an average of the numbers $\lambda^{2j}$ with weights proportional to $\alpha^{2j}/(2j(2j-1))$. As $\alpha$ grows these weights move toward larger $j$, and the ratio is therefore nonincreasing in $\alpha$. Its value at $\alpha=1$ is $\Gamma$, and $F(\lambda)\ge\Gamma F(1)$ follows. Combining,
\begin{equation}
G=D_{\mathcal V}-D_{\mathcal W}\ge(\Gamma-\pi)\,D_{\rm full}-(1-\pi)\,D_\Xi\ge0
\end{equation}
under the hypothesis.
\end{proof}

Theorem~\ref{thm:diagdiv} replaces a curvature bound with constant $0.7022\ldots$ by a divergence bound with constant $0.9418\ldots$. Both theorems are valid implications. Their hypotheses, however, fail at every noise level, as the following construction shows. Write $H_*(s)=h\big((1-s)/2\big)$ for the entropy of an equal mixture of two pure states with overlap $s$, and let $\Xi_t$ denote a pure-state channel with overlap $t$; thus $\Xi=\Xi_c$.

\begin{proposition}[Adjacent Hamming layers]\label{prop:layers}
Fix $0<q<3/4$, let $m=2L+1$, let $X$ be a uniform bit, and given $X=x$ let $Y\in\{0,1\}^m$ be uniform among the words of weight $L+x$. Then:
\begin{enumerate}
\item[(a)] The realizable states $\rho_{XC_c}=\frac12\sum_{x=0}^1|x\rangle\langle x|\otimes\Xi^{\otimes m}(\Unif_{L+x})$, where $\Unif_k$ is the uniform law on the words of weight $k$, satisfy $D_\Xi/D_{\rm full}\to1$ as $m\to\infty$. In particular the hypothesis of Theorem~\ref{thm:diagdiv} fails.
\item[(b)] The traceless directions defined by the actual hybrid side outputs $C=\mathcal W^{\otimes m}(Y)$ satisfy $Q_2/Q_1\to1$, and the hypothesis of Theorem~\ref{thm:diagreduction} fails.
\item[(c)] For the diagonal input $(X,Y)$ on $m+1$ qubits, the first hybrid term $G_1$ of Theorem~\ref{thm:hybrid} is negative for all sufficiently large $m$.
\end{enumerate}
For $m=1$ the input is $(I+Z\otimes Z)/4$; at $q=0.18$ one finds $G_1=-0.0061424\ldots$, while $G_1+G_2=0.0244\ldots>0$, in agreement with Theorem~\ref{thm:rankone}.
\end{proposition}

\begin{proof}
Let $C_t=\Xi_t^{\otimes m}(Y)$ and $A=\Xi_c(X)$, generated independently of $C_t$ given $X$. Since $X$ is uniform, $D_{\rm full}=I(X;C_c)$, $D_\Xi=I(A;C_c)$ and $D_{\rm full}-D_\Xi=I(X;C_c\mid A)$. Represent $\Xi_t$ by $|b\rangle\mapsto T|b\rangle$ with $T=\sqrt{I+t\sigma^x}=(1-t^2)^{1/4}e^{\theta\sigma^x/2}$, $\tanh\theta=t$. The two side states are $\binom mL^{-1}T^{\otimes m}P_{L+x}T^{\otimes m}$, where $P_k$ projects onto the words of weight $k$, that is, onto $J_z=\pm\frac12$. In the decomposition of $(\mathbb C^2)^{\otimes m}$ into spins $j=r+\frac12$, $0\le r\le L$, and multiplicity spaces~\cite{BoteroMejia18}, each $P_{L+x}$ has rank one on the spin factor, and $T^{\otimes m}$ acts there as a scalar times $e^{\theta J_x}$. Hence the state of $C_t$ splits into orthogonal blocks with probabilities $p_j$, the same for both values of $X$ by the bit-flip symmetry, and in block $j$ it is a pure pair of overlap $d_j$ tensored with a common maximally mixed multiplicity state. The joint pair $(A,C_t)$ has overlap $cd_j$ in block $j$, and therefore
\begin{equation}\label{eq:layers}
I(X;C_t)=\sum_jp_jH_*(d_j),\qquad I(X;C_t\mid A)=\sum_jp_j\big[H_*(cd_j)-H_*(c)\big].
\end{equation}
Explicitly, with $a_s=[z^s]\big(1+t^2+t(z+z^{-1})\big)^r$ and $D_r=a_0+ta_1$, one has $d_j=(a_1+ta_0)/D_r$ and $p_j=\big[\binom m{L-r}-\binom m{L-r-1}\big]\binom mL^{-1}(1-t^2)^{L-r}D_r$. Dividing $a_0$ and $a_0-a_1$ by $(1+t)^{2r}$ turns them into integrals over the circle against $\big(1-\frac{4t}{(1+t)^2}\sin^2\frac u2\big)^r$ with factors $1$ and $1-\cos u$, of orders $r^{-1/2}$ and $r^{-3/2}$; together with $1-d_j=(1-t)(a_0-a_1)/D_r$ and $a_0\le D_r\le(1+t)a_0$ this gives $1-d_j=\Theta_t(1/r)$. Measuring $J_x$ on $C_t$ gives mean $mt/2$ and variance $m(1-t^2)/4$ for either value of $X$, and $|J_x|\le j$ in block $j$; by Chebyshev's inequality the blocks with $j<mt/4$ carry probability $O_t(1/m)$. In the remaining blocks $1-d_j=\Theta_t(1/m)$. Since $H_*(d)$ behaves like $\frac{1-d}2\ln\frac{2e}{1-d}$ as $d\to1$ and $H_*$ is Lipschitz on $[0,c]$, \eqref{eq:layers} gives $I(X;C_t)=\Omega_t(\ln m/m)$ and $I(X;C_t\mid A)=O_{t,c}(1/m)$. Taking $t=c$ proves (a).

For (b) and (c), at $k=1$ all side outputs use $\mathcal W$; call them $C=\mathcal W^{\otimes m}(Y)$, generated independently of $A_{\mathcal W}=\mathcal W(X)$ given $X$, and write $B=\mathcal V(X)$. There are physical postprocessings $\Xi_\lambda\to\mathcal W\to\Xi_c$: the pure pair $\sqrt\pi|x\rangle\oplus\sqrt{1-\pi}|\xi_x\rangle$ has overlap $(1-\pi)c=\lambda$ and becomes $\mathcal W(x)$ when the summand label is dephased, and a revealed bit can be replaced by $|\xi_x\rangle$. Data processing on the side system and~\eqref{eq:layers} give $I(X;C)\ge I(X;C_c)=\Omega(\ln m/m)$ and
\begin{equation}
I(X;C)-I(A_{\mathcal W};C)=I(X;C\mid A_{\mathcal W})\le I(X;C_\lambda\mid A_{\mathcal W})=(1-\pi)I(X;C_\lambda\mid A)=O(1/m),
\end{equation}
since the revealing branch of $A_{\mathcal W}$ leaves no conditional information.

For (b), let $(R,D)$ be the pair defined by $\rho_{XC}$, a traceless direction because $X$ is uniform. Then $I(X;C)$ and $I(A_{\mathcal W};C)$ are the symmetrized divergences of the pairs $(R,D)$ and $(\mathcal W(u)\otimes R,\Delta_{\mathcal W}\otimes D)$. The site channel $\mathcal W$ does not increase $\tr Y_+$ for Hermitian $Y$, and the function $H$ in the proof of Lemma~\ref{lem:integration} can only decrease when $\mathcal W$ is applied. All moments $m_j$ therefore decrease, and the moment expansion gives
\begin{equation}
0\le Q_1-Q_2\le2\big[I(X;C)-I(A_{\mathcal W};C)\big]=O(1/m),\qquad Q_1\ge I(X;C)/\ln2=\Omega(\ln m/m),
\end{equation}
the second by the hinge bound $m_j\le m_1/(2j-1)$. Hence $Q_2/Q_1\to1$.

For (c), on the receiver side $f(\lambda u)\le\lambda^2f(u)$ term by term, and the representation $F(t)=\int f(t\alpha)\,d\nu(\alpha)$ in the proof of Theorem~\ref{thm:diagdiv} gives $I(B;C)\le\lambda^2I(X;C)$. Hence $G_1=I(B;C)-I(A_{\mathcal W};C)\le-(1-\lambda^2)I(X;C)+O(1/m)<0$ for large $m$. For $m=1$ the two bits agree, and with $s=\sqrt{c^2+(1-c^2)\lambda^2}$ the flag decomposition gives $I(B;C)=\pi f(\lambda)+(1-\pi)[H_*(c)-H_*(s)]$ and $I(A_{\mathcal W};C)=\pi^2\ln2+2\pi(1-\pi)H_*(c)+(1-\pi)^2[2H_*(c)-H_*(c^2)]$, whose values at $q=0.18$ are $0.1470518\ldots$ and $0.1531942\ldots$.
\end{proof}

Table~\ref{tab:layers} lists finite values of the ratio in (a), computed from~\eqref{eq:layers} and confirmed by direct diagonalization for $m\le5$. The proof bounds the deficit $1-D_\Xi/D_{\rm full}$ by $O(1/\ln m)$, and the convergence is indeed slow.

\begin{table}[t]
\centering
\begin{tabular}{ccccc}
\toprule
$q$&$m$&$D_{\rm full}$&$D_\Xi/D_{\rm full}$&$\eta_*(q)$\\
\midrule
0.010&5&0.005639521&0.329187&0.941834\\
0.010&64001&$9.40\times10^{-7}$&0.681445&0.941834\\
0.100&3&0.074138028&0.442383&0.621401\\
0.100&51&0.006396583&0.625582&0.621401\\
0.100&64001&$9.54\times10^{-6}$&0.799803&0.621401\\
0.150&3&0.112341406&0.494731&0.478894\\
\bottomrule
\end{tabular}
\caption{The adjacent-layer states of Proposition~\ref{prop:layers}. The ratio exceeds $\eta_*(q)$ already at $m=51$ for $q=0.1$ and at $m=3$ for $q=0.15$.}
\label{tab:layers}
\end{table}

For arbitrary quantum side information no contraction below one is possible, as the pair function in the proof of Proposition~\ref{prop:Gneg} shows. Proposition~\ref{prop:layers} shows that restricting to realizable side information does not help: realizable states produced by the channel itself reach the same limit. A proof for diagonal inputs must therefore use cancellations between different hybrid terms, as happens in the two-qubit example, rather than the sign of each term.

The adjacent-layer family itself shows such a cancellation at low noise.

\begin{proposition}[Cancellation on a Hamming layer]\label{prop:cancel}
Let $N=m+1$ be even and let $\rho_N$ be the normalized projector onto the span of the computational basis states of weight $N/2$. For each fixed $0<q\le0.01$, the first hybrid term of $\rho_N$ is negative for every ordering of the sites once $N$ is large enough, while $D_E<D_B$ for every even $N\ge2$.
\end{proposition}

\begin{proof}
Replacing $X$ by $1-X$ in Proposition~\ref{prop:layers} turns $(X,Y)$ into the uniform law on the middle layer, since the two portions of the layer have equal size $\binom mL=\binom m{L+1}$. The bit flip is a local unitary that commutes with the channel up to unitaries on the outputs, and it preserves every hybrid term. The middle layer is invariant under permutations, and the first hybrid term is therefore the same for every choice of the first site; by Proposition~\ref{prop:layers}(c) it is negative for large $N$.

For the sum, let $q=0.01$ and let $Z$ be uniform on $\{0,1\}^N$, $B$ its image under the binary symmetric channel of crossover $\pi=2q/3$, and $P_{\rm mid}$ the receiver output law of $\rho_N$, which is diagonal. Bayes' rule gives $2^NP_{\rm mid}(b)=\Pr(|Z|=N/2\mid B=b)\big/\big(2^{-N}\binom N{N/2}\big)$. Given $B=b$ the bits of $Z$ are independent with sign means $\pm\lambda$, and each has characteristic function of modulus $\sqrt{1-a\sin^2(t/2)}$ with $a=1-\lambda^2$. Fourier inversion, $1-x\le e^{-x}$ and $\sin(|t|/2)\ge|t|/\pi$ on $[-\pi,\pi]$, with $\pi$ here the circle constant, give $\Pr(|Z|=N/2\mid B=b)\le\sqrt{\pi/(2Na)}$. The denominator is at least $1/\sqrt{2N}$, by induction from $N=2$. Hence $2^N\max_bP_{\rm mid}(b)\le\sqrt{\pi/a}<10.90\le C_{\max}$, and Lemma~\ref{lem:flat} gives $D_B\ge\kappa(10.90)g_B>r_*g_B\ge g_E\ge D_E$, where $g_B>0$ because the input is not maximally mixed. Lemma~\ref{lem:slack}(c) extends $D_E<D_B$ to every $q\le0.01$.
\end{proof}

For this family, therefore, later hybrid terms compensate for the negative first term. The argument is specific to the family and leaves the general diagonal problem open.

\begin{figure}[t]
\centering
\includegraphics[width=\textwidth]{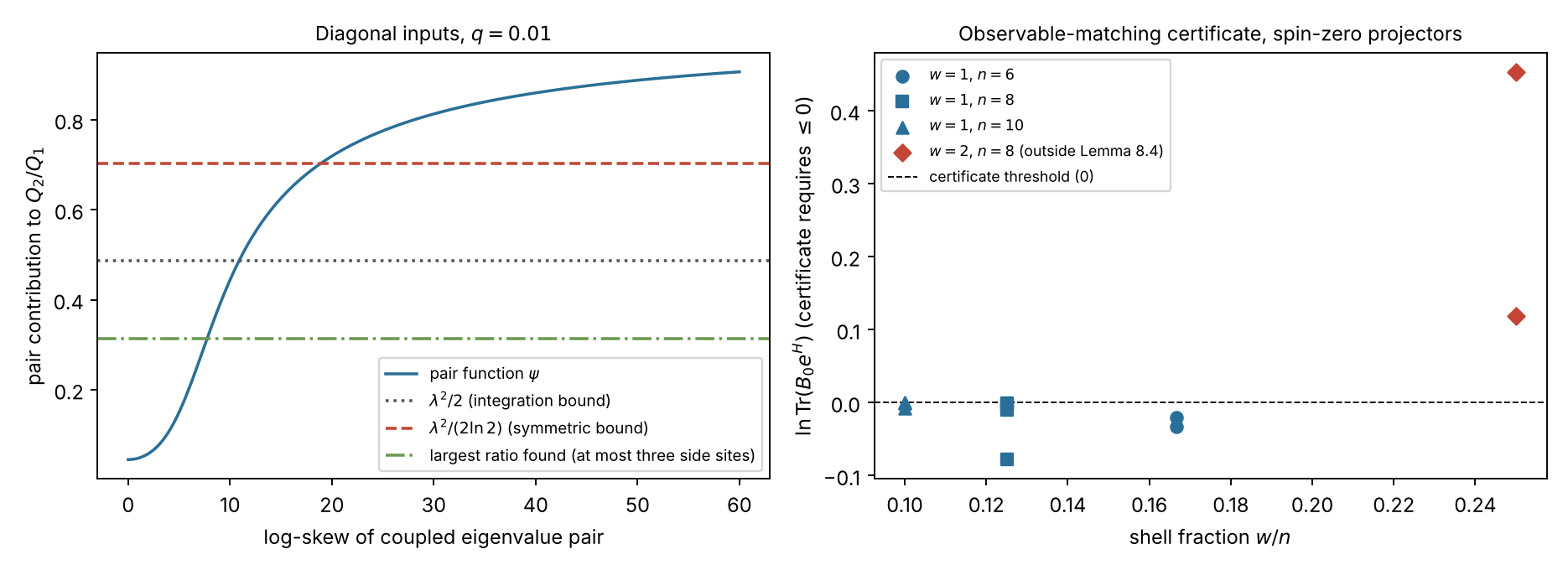}
\caption{Left: the pair function governing $Q_2/Q_1$ for diagonal inputs at $q=0.01$, compared with the two sufficient thresholds and the largest ratio found by a search over backgrounds with at most three side sites; by Proposition~\ref{prop:layers} the supremum over realizable directions is one. Right: the observable-matching certificate of Section~\ref{sec:red} for the projectors of Table~\ref{tab:cert}. The certificate of Proposition~\ref{prop:cert} is an asymptotic condition, and all points lie outside its range $q\le0.01$; they illustrate the size of $\ln\tr(B_0e^H)$ and neither establish nor contradict that condition. The points with $w=1$ are negative. At $w/n=1/4$ the value is positive, while the shell gains of these projectors are negative.}
\label{fig:diag}
\end{figure}

\begin{observation}
A Nelder--Mead search over background laws at $q=0.01$, with $25$ random starting points for each number $m\le3$ of side sites and the random generator \texttt{numpy.random.default\_rng(5)}, found largest ratios $Q_2/Q_1$ of $0.16547$, $0.30657$ and $0.31291$ for $m=1,2,3$ (Figure~\ref{fig:diag}). These values are lower bounds for the supremum, which equals one by Proposition~\ref{prop:layers}(b). One tempting shortcut bounds the environment kernel entrywise by an arithmetic--geometric mean and then appeals to the Schur product theorem. That theorem requires positive semidefinite factors, and the direction matrices here are indefinite: the Hadamard square of $\begin{psmallmatrix}1&2\\2&1\end{psmallmatrix}$ has the eigenvalue $-3$. The scalar arithmetic--geometric mean inequality for nonnegative entries remains valid.
\end{observation}

\section{Reduction of the full problem}\label{sec:red}

This section collects four reductions. Each changes the gain by at most $o(n)$, and together they carry the full problem to inputs with a large symmetry group.

\begin{theorem}[Central shell]\label{thm:shell}
Let $0<q<1$, let $w_n=\lfloor nq\rfloor$, and let $\mathcal N_w$ be the channel that applies a uniformly random Pauli operator of weight $w$. Uniformly in the input,
\begin{equation}
\big|\Ic(\rho,\Dq^{\otimes n})-\Ic(\rho,\mathcal N_{w_n})\big|\le H(F)\le\ln(n+1)+\E K\,\ln(3n)=O(\sqrt n\log n),
\end{equation}
where $F$ and $K$ are defined in the proof. Define the shell gain $F_w(\rho)=\Ic(\rho,\mathcal N_w)-n\ln2+\ln M_w$ with $M_w=\binom nw3^w$, the number of Pauli strings of weight $w$. Since $\ln M_{w_n}=n\Hn(p)+O(\ln n)$, the gain $\Ic(\rho,\Dq^{\otimes n})-n\hh\ln2$ and $F_{w_n}(\rho)$ differ by $O(\sqrt n\log n)$, uniformly in $\rho$.
\end{theorem}

\begin{proof}
Draw $L\sim\mathrm{Bin}(n,q)$, a uniformly random ordering of the sites and independent uniform labels in $\{X,Y,Z\}$. Errors on the first $L$ sites realize the independent law and errors on the first $w_n$ sites realize the shell law. The two errors differ by a Pauli operator $F$ supported on $K=|L-w_n|$ sites, and $E_1\rho E_1^\dagger=F(E_2\rho E_2^\dagger)F^\dagger$. Conditioned on $F$ the two channels differ by a unitary on the receiver, and the two flagged coherent informations coincide. Discarding the classical flag $F$ changes each coherent information by an amount in $[0,H(F)]$. Since $F$ is determined by $K$, its support and its labels, $H(F)\le\ln(n+1)+\E\ln\big(\binom nK3^K\big)\le\ln(n+1)+\E K\ln(3n)$, and $\E K=O(\sqrt n)$. The estimate for $\ln M_w$ is type counting.
\end{proof}

\begin{theorem}[Total spin zero]\label{thm:singlet}
If some input has positive gain at some block length, then there exist projectors supported on the total-spin-zero sector whose gain through the central-shell channel is linear in the block length.
\end{theorem}

\begin{proof}
Pair the input with a collectively rotated copy whose mean spin is reversed. Gains add and the total mean spin vanishes; taking $k$ copies of the pair on $N=2nk$ qubits gives $\E\,\mathbf S^2=O(N)$ because the cross terms vanish. The collective twirl pinches onto the spin-$J$ blocks and depolarizes each representation factor $V_J$, of dimension at most $N+1$ on the receiver and at most $2N+1$ on the environment. It admits at most $\sum_J(2J+1)^2$ Kraus operators, a number polynomial in $N$, on the receiver and on the environment, whose representation is the adjoint plus the trivial representation on each site. By the dilation entropy bound, both output entropies therefore change by $O(\log N)$, while $D_B$ does not increase. Splitting into sectors costs at most the entropy of the sector label, which is at most $\ln(N+1)$, and Markov's inequality gives $\Pr[J>N^{3/4}]=O(N^{-1/2})$. Since each sector has gain $O(N)$, some sector with $J\le N^{3/4}$ retains a linear gain. The state of that sector has the form $I/d_J\otimes\omega_J$. Couple $V_J$ to a spin-$J$ copy carried by $2J$ additional qubits in the symmetric subspace, forming the singlet of the two spins. This produces a state of total spin zero with the given marginal. The receiver and environment marginals of the original qubits are unchanged, and subadditivity and the Araki--Lieb inequality bound the change of every entropy by the logarithm of the added output dimension, which costs $O(J)=O(N^{3/4})$. Finally, fix a sufficiently large resulting block and apply the type argument of Proposition~\ref{prop:proj} to its tensor powers; tensor products of spin-zero states have spin zero, and the nonzero spectral projectors used there are supported on the total-spin-zero sector. Theorem~\ref{thm:shell} transfers the conclusion to the central shell.\end{proof}

On the total-spin-zero sector the Stinespring isometry of the shell channel acquires a rigid structure.

\begin{theorem}[Paired multiplicity channels]\label{thm:perm}
For inputs on the total-spin-zero sector,
\begin{equation}
\mathsf V|\psi\rangle=\sum_J\sqrt{p_J}\,|\Omega_J\rangle\otimes\mathsf W_J|\psi\rangle,
\end{equation}
where $\mathsf V$ is the Stinespring isometry of the shell channel, $|\Omega_J\rangle$ is the singlet of the receiver and environment spin-$J$ factors, the weights $p_J$ do not depend on the input, the sum runs over the $J$ with $p_J>0$, and the $\mathsf W_J$ are isometries into the products of the multiplicity spaces. Hence $\Ic(\rho)=\sum_Jp_J\Ic(\rho,\mathsf W^B_J)$, where $\mathsf W^B_J$ is the channel to the receiver multiplicity space. If $\omega_0$ denotes the maximally mixed state on the sector, then
\begin{equation}
F_w(\rho)-F_w(\omega_0)=\chi_E(\varpi)-\chi_B(\varpi),\qquad\big|F_w(\omega_0)\big|\le\ln\frac{2^n}{d_0}=O(\log n),
\end{equation}
where $F_w$ is the shell gain of Theorem~\ref{thm:shell}, $d_0=\binom n{n/2}/(n/2+1)$ is the dimension of the sector, and $\chi_E(\varpi)$ and $\chi_B(\varpi)$ are the Holevo informations of the two outputs about a uniformly random permutation $\varpi$ of the qubits of the input. In terms of the permutation-averaged outputs $B_0=\mathcal N_w(\omega_0)$ and $E_0=\mathcal N_w^c(\omega_0)$, one has $\chi_X(\varpi)=D(X_\rho\|X_0)$ for $X=B,E$, and $D(X_\rho\|\tau_X)=\chi_X(\varpi)+D(X_0\|\tau_X)$ for the uniform references $\tau_X$. The second moment of the total spin of the receiver output is $\E[J(J+1)]=2w-\frac{4w(w-1)}{3(n-1)}$.
\end{theorem}

\begin{proof}
The isometry commutes with collective rotations and maps the spin-zero sector into the joint spin-zero sector of receiver and environment, where receiver spin $J$ pairs with environment spin $J$ in the unique singlet. For the component $X_J$ of $\mathsf V$ in the spin-$J$ sector, the operator $X_J^\dagger X_J$ commutes with the irreducible action of the symmetric group on the spin-zero multiplicity space and is therefore a multiple $p_J$ of the identity. Spin labels are orthogonal on both sides, and the terms $H(p_J)$ and $\sum_Jp_J\ln(2J+1)$ cancel in the coherent information. The symmetric-group twirl of $\rho$ is $\omega_0$ and both channels are covariant under permutations; for an orbit, the Holevo quantity equals $D(X\|\mathrm{twirl}\,X)$, which gives the identity. The uniform references are the outputs of $I/2^n$, and $\omega_0\le(2^n/d_0)\,I/2^n$; by data processing both shell divergences of $\omega_0$ lie in $[0,\ln(2^n/d_0)]$, which bounds $|F_w(\omega_0)|$. For the second moment, a two-site Pauli term has multiplier $a_2=1-\frac{8w}{3n}+\frac{16w(w-1)}{9n(n-1)}$ under $\mathcal N_w$, the spin-zero input has pair contribution $-3n/4$ to $\mathbf S^2$, and the output moment is $\frac{3n}4(1-a_2)$, which equals the displayed expression. We also confirmed it exactly for $n\le8$.
\end{proof}

The identity of Theorem~\ref{thm:perm} reduces the problem to a comparison between two Holevo quantities. The next lemma matches every observable of the environment with an observable of the receiver that has the same expectation on every input.

\begin{lemma}[Observable matching]\label{lem:match}
Let $\mathcal N=\mathcal N_w$ be the shell channel and $\mathcal N^c$ its complement, with environment basis indexed by $T_w$, the set of Pauli strings of weight $w$. Every environment observable $K$ pulls back to $X_K=|T_w|^{-1}\sum_{e,f\in T_w}K_{fe}f^\dagger e$, which is supported on Pauli weights at most $2w$. The receiver multipliers $a_j$ satisfy
\begin{equation}
3(n-j)\,a_{j+1}=(3n-4w-2j)\,a_j-j\,a_{j-1},\qquad a_0=1,\quad a_1=1-\tfrac{4w}{3n},
\end{equation}
and when $w\le0.01\,n$ one has $a_{j+1}>0.98\,a_j>0$ for $j<2w$. Consequently the operator $H=\sum_{|s|\le\min(n,2w)}\frac{x_s}{a_{|s|}}P_s$, with $x_s$ the Pauli coefficients of $X_K$, satisfies $\tr\,\mathcal N(\rho)H=\tr\,\mathcal N^c(\rho)K$ for every input.
\end{lemma}

\begin{proof}
One has $a_j=\mathcal K_w(j)/\mathcal K_w(0)$, where $\mathcal K_w$ is the quaternary Krawtchouk polynomial of degree $w$~\cite{MacWilliamsSloane77}; reciprocity gives $a_j=\mathcal K_j(w)/\mathcal K_j(0)$. The three-term recurrence of Krawtchouk polynomials in the degree, together with $(j+1)\binom n{j+1}=(n-j)\binom nj$ and $(n-j+1)\binom n{j-1}=j\binom nj$, yields the stated recurrence. For positivity, $a_1=1-\frac{4w}{3n}\ge\frac{74}{75}>0.98$. If $a_{j-1}\le a_j/0.98$, the recurrence gives
\begin{equation}
\frac{a_{j+1}}{a_j}\ge1-\frac{4w+j/49}{3(n-j)}\ge1-\frac{0.04+0.02/49}{2.94}>0.98
\end{equation}
for $1\le j<2w\le0.02n$, which closes the induction. The channel $\mathcal N$ acts diagonally on Pauli operators with multiplier $a_{|s|}$, and the pullback $X_K$ is supported on weights at most $2w$.
\end{proof}

Outside the range $w\le0.01n$ the multipliers must be checked separately, and matching can fail: for $n=4$ and $w=3$ one has $a_1=0$, while $X_K$ can contain $Z_1$, for instance from a Hermitian $K$ with entries $\pm i$ connecting the shell labels $X_1X_2X_3$ and $Y_1X_2X_3$.
The samples in Table~\ref{tab:cert} lie outside $w\le0.01n$, but every multiplier they use is nonzero: for $w=1$, $a_j=1-4j/(3n)$ for $j\le2$, and for $(n,w)=(8,2)$ the multipliers for $j=1,2,3,4$ are $2/3$, $25/63$, $4/21$ and $1/21$.

For the optimal environment witness the matched receiver observable has a further property, which simplifies the receiver side of the comparison to averages over spin blocks.

\begin{lemma}[Commutation]\label{lem:commute}
Let $B_0=\mathcal N(\omega_0)$ and $E_0=\mathcal N^c(\omega_0)$ be the outputs of the maximally mixed state on the total-spin-zero sector, and fix $\delta\in(0,1)$. For a projector $P$ on that sector, let $E_P$ be the environment output of $P/\mathrm{rank}\,P$, put $E'=(1-\delta)E_P+\delta E_0$, let $K=\ln E'-\ln E_0$ on the support of $E_0$, extended by zero, and let $H$ be the matched receiver observable of Lemma~\ref{lem:match}. Then $[\ln B_0,H]=0$, with $\ln B_0$ taken on the support of $B_0$, and consequently
\begin{equation}
\ln\tr e^{\ln B_0+H}=\ln\tr\big(B_0e^H\big)=\ln\sum_Jp_J\big\langle e^{h_J}\big\rangle_{M_J},
\end{equation}
where $H=\bigoplus_J\mathbb 1\otimes h_J$ in the decomposition of the receiver space into spin-$J$ factors and multiplicity spaces $M_J$, and $\langle\cdot\rangle_{M_J}$ is the normalized trace on $M_J$. Moreover $\ln\tr e^{\ln E_0+K}=0$ and $D(E_P\|E_0)-\tr E_PK=D(E_P\|E')\le-\ln(1-\delta)$.
\end{lemma}

\begin{proof}
Since $P/\mathrm{rank}\,P\le(d_0/\mathrm{rank}\,P)\,\omega_0$, the output supports are contained in those of $E_0$ and $B_0$. Both $E'$ and $E_0$ are invariant under the rotation representation on the environment, and $K$ is invariant as well. By covariance the pullback $X_K$ is invariant under collective rotations, and division of its coefficients by multipliers that depend only on weight preserves this invariance. The state $B_0$ is invariant under rotations and permutations and is therefore a function of $\mathbf S^2$ by Schur--Weyl duality, which commutes with every rotation-invariant operator. The last two identities follow from $\tr E'=1$ and $E'\ge(1-\delta)E_P$.
\end{proof}

\begin{proposition}[Certificate]\label{prop:cert}
Let $0<q\le0.01$ and $w=\lfloor nq\rfloor$. Suppose that
\begin{equation}
\limsup_{n\to\infty,\ n\ \mathrm{even}}\ \frac1n\,\sup_P\,\ln\tr\big(B_0e^{H_P}\big)\le0,
\end{equation}
where the supremum runs over projectors $P$ on the total-spin-zero sector and $H_P$ is the matched observable of Lemma~\ref{lem:commute}. Then Conjecture~\ref{conj:main} holds at $q$.
\end{proposition}

\begin{proof}
The variational formula $D(\rho\|\sigma)=\sup_K\{\tr\rho K-\ln\tr e^{\ln\sigma+K}\}$~\cite{Petz88}, Lemma~\ref{lem:match} and Lemma~\ref{lem:commute} give $D(E_P\|E_0)\le\tr E_PK-\ln(1-\delta)=\tr B_PH_P-\ln(1-\delta)\le D(B_P\|B_0)+\ln\tr(B_0e^{H_P})-\ln(1-\delta)$. Here $\delta$ is fixed; a choice $\delta_n$ that depends on $n$ would need $-\ln(1-\delta_n)=o(n)$. Hence $\chi_E-\chi_B\le o(n)$ uniformly in $P$, and Theorems~\ref{thm:perm}, \ref{thm:singlet} and~\ref{thm:shell}, Proposition~\ref{prop:proj} and Lemma~\ref{lem:slack} complete the proof.
\end{proof}

\begin{observation}
Table~\ref{tab:cert} lists tests of the certificate on explicit projectors, each specified by a random seed as described in Appendix~\ref{app:numerics}, with $\delta=10^{-6}$. Expectation matching holds to $10^{-16}$, and $\ln\tr(B_0e^H)$ coincides with $\ln\tr e^{\ln B_0+H}$, as Lemma~\ref{lem:commute} predicts. For $w=1$ the certificate is negative in every case. In separate samples of $40$ random projectors of random rank below $d_0$ for each of $n=6,8,10$ with $w=1$, every projector had $\chi_E<\chi_B$; the largest values of $\chi_E-\chi_B$ were $-0.032$, $-0.014$ and $-0.003$, attained at rank $d_0-1$. The full sector projector gives $\chi_E=\chi_B=0$, and the difference approaches zero as the rank approaches $d_0$.
\end{observation}

\begin{table}[t]
\centering
\begin{tabular}{cccccccc}
\toprule
$n$&$w$&rank&seed&$\ln\tr(B_0e^H)$&$\chi_E$&$\chi_B$&$F_w(P)$\\
\midrule
6&1&2&1&$-0.0334$&0.0571&0.2889&$-0.913$\\
6&1&3&2&$-0.0205$&0.0359&0.1514&$-0.796$\\
8&1&1&3&$-0.0781$&0.0971&1.4834&$-2.367$\\
8&1&4&4&$-0.0104$&0.0136&0.3889&$-1.356$\\
8&1&8&5&$-0.0031$&0.0039&0.1200&$-1.097$\\
8&1&13&6&$-0.0003$&0.0004&0.0116&$-0.992$\\
10&1&4&9&$-0.0083$&0.0097&1.0826&$-2.301$\\
10&1&21&10&$-0.0008$&0.0009&0.1357&$-1.363$\\
10&1&41&11&$-0.00002$&0.00002&0.0032&$-1.231$\\
\midrule
8&2&8&7&$+0.1192$&0.0244&0.0239&$-0.0265$\\
8&2&4&8&$+0.4533$&0.0872&0.0864&$-0.0261$\\
\bottomrule
\end{tabular}
\caption{Finite illustrations of the certificate of Proposition~\ref{prop:cert}. The proposition is asymptotic: it requires $n^{-1}\sup_P\ln\tr(B_0e^{H_P})$ to have nonpositive limit superior, and it allows positive values that grow sublinearly. All rows have $w/n\ge0.1$, outside the range $q\le0.01$ of Proposition~\ref{prop:cert}, although every multiplier they use is nonzero; they neither establish nor contradict its hypothesis. Here $\chi_E=D(E_P\|E_0)$ and $\chi_B=D(B_P\|B_0)$ are taken relative to the permutation-averaged outputs, and $F_w(P)=\chi_E-\chi_B+F_w(\omega_0)$ is the shell gain with uniform references; $F_w(\omega_0)$ equals $-0.681$, $-0.981$, $-1.228$ and $-0.0270$ for $(n,w)=(6,1)$, $(8,1)$, $(10,1)$ and $(8,2)$. In the last two rows the certificate is positive and $\chi_E>\chi_B$, yet the shell gain is negative.}
\label{tab:cert}
\end{table}

\section{Open problems}\label{sec:open}

We begin with the inequality that is equivalent to the conjecture. For $0<q<1/4$ and even $n$ let $w=\lfloor nq\rfloor$, let $T_w$ be the set of Pauli strings of weight $w$, and let $B_P$ and $E_P$ be the receiver and environment outputs of the central-shell channel for the normalized projector $P/\mathrm{rank}\,P$. The shell gain of Theorem~\ref{thm:shell} is
\begin{equation}
F_w(P/\mathrm{rank}\,P)=\big[\ln|T_w|-S(E_P)\big]-\big[n\ln2-S(B_P)\big],
\end{equation}
the difference of the environment and receiver divergences to the uniform references on the shell.

\begin{conjecture}[Single-shell permutation inequality]\label{conj:final}
There exists $q\in(0,1/4)$ with the following property:
\begin{equation}
\limsup_{n\to\infty,\ n\ \mathrm{even}}\ \frac1n\,\sup_PF_{\lfloor nq\rfloor}(P/\mathrm{rank}\,P)\le0,
\end{equation}
the supremum being over projectors $P$ supported on the total-spin-zero sector of $n$ qubits. Equivalently, by Theorem~\ref{thm:perm}, $\chi_E(\varpi)-\chi_B(\varpi)\le o(n)$ uniformly over such projectors.
\end{conjecture}

\begin{theorem}[Equivalence]\label{thm:equiv}
For each $q\in(0,1/4)$, the property in Conjecture~\ref{conj:final} holds at $q$ if and only if $Q(\Dq)=\hh(q)$. If it holds at some $q_*$, then $Q(\Dq)=\hh(q)$ on the whole interval $[0,q_*]$, and necessarily $q_*\le q_b$.
\end{theorem}

\begin{proof}
Suppose that $Q(\Dq)>\hh(q)$. Some input then has positive gain at some block length, and Theorem~\ref{thm:singlet} produces projectors on the total-spin-zero sector whose shell gain is linear along a sequence of even block lengths, which violates the property. Conversely, if $Q(\Dq)=\hh(q)$, Lemma~\ref{lem:slack}(b) gives $D_E\le D_B$ for every input and block length, and Theorem~\ref{thm:shell} bounds every shell gain by $O(\sqrt n\log n)$, uniformly in the input. An equality point has $\hh(q_*)=Q(\mathcal D_{q_*})\ge0$. If the property holds at $q_*$, Lemma~\ref{lem:slack}(b) and~(c) give $D_E\le D_B$ for all inputs at every $q\le q_*$, and Lemma~\ref{lem:slack}(a) gives $Q(\Dq)=\hh(q)$ there, since $\hh(q)\ge\hh(q_*)\ge0$. The bound $q_*\le q_b$ is Theorem~\ref{thm:ceiling}.
\end{proof}

Beyond Conjecture~\ref{conj:final}, four questions seem to us both natural and within reach.

\emph{Stabilizer codes up to $q_b$.} Theorems~\ref{thm:allstab} and~\ref{thm:cssproved} settle code states for $q\le(2-\sqrt3)/4$ and, for CSS codes, $q\le q_c$. The local theory suggests that the true range for code states may extend to $q_b$. The remaining windows are $(q_s,q_b]$ for stabilizer code states, with $q_s=(2-\sqrt3)/4$, and $(q_c,q_b]$ for CSS code states. Theorem~\ref{thm:steprange} shows that the step-by-step receiver test cannot go beyond $q_c$, and closing either window requires a sharper estimate of the environment than the R\'enyi bound of Lemma~\ref{lem:envZ}, a sharper bound on the receiver than~\eqref{eq:steprange}, or both.

\emph{Logical states.} Code states are the maximally mixed states of their codes. For a general logical state on a stabilizer code, Proposition~\ref{prop:logical} reduces the gain to logical channels conditioned on the syndrome. A version of Theorem~\ref{thm:allstab} for those channels would cover all inputs supported on a single syndrome space.

\emph{Diagonal inputs.} Proposition~\ref{prop:layers} rules out a proof term by term in the hybrid decomposition. In the two-qubit example the negative first term is compensated by the second. An argument that groups sites, or that compares the whole hybrid sum at once, is needed.

\emph{The collision method beyond codes.} The proof of Theorem~\ref{thm:collision} compares a noisy observation with an erasure observation and then counts surviving configurations. For a general input the receiver and environment no longer see a uniform codeword, but the permutation symmetry of Section~\ref{sec:red} may offer a substitute for linearity.

\section{Discussion}\label{sec:discussion}

The divergence form of the hashing gap turns a question about regularized capacities into a contest between two observers. The receiver and the environment each see the same random Pauli twirl of the input, and the conjecture asserts that the receiver always learns at least as much. Every result in this paper is a way of refereeing that contest for a class of inputs, and the results show where it is easy and where it is hard.

Near the maximally mixed input the contest is decided by curvature. Each weight-$w$ direction contributes $\lambda^{2w}$ to the receiver and at most $\beta^w$ to the environment, and the comparison is sharp on the exponential scale. The threshold $q_b$ at which $\beta=\lambda^2$ is a genuine phase boundary for the local problem: up to it every finite block is locally optimal, and above it long parity checks eventually favour the environment. The same comparison of $\lambda^2$ with $\beta$ reappears in the weight-profile theorem and in the single-stabilizer theorem. For stabilizer code states, a degenerate code can beat hashing for $q<q_b$ only by containing many light stabilizers, densely packed inside indecomposable blocks of high rate.

The code-state results show how far a classical reformulation can go. For CSS codes, once the bit-flip and phase-flip parts are separated, the problem becomes one about binary linear codes. The MacWilliams identity turns the receiver's syndrome information into the equivocation of the dual code, a R\'enyi bound turns equivocation into a weight enumerator, and a variational argument reduces the remaining comparison to the collision covariance inequality. That inequality has no quantum content and no noise threshold, and its proof is short once the right comparison is found: revealing a bit with probability $\zeta^2$ concentrates the posterior at least as much as observing it through a noisy sign of mean $\zeta$, and the codewords that survive a random erasure pattern are counted by a rank and a nullity that are both increasing, which Harris's inequality controls. Lifting the Pauli group to three binary variables per site carries the argument to every stabilizer code. The thresholds obtained in this way, $q_c$ and $(2-\sqrt3)/4$, come from comparing the R\'enyi bound on the environment with the receiver bound, not from the collision inequality, which holds at every noise level. An entropy inequality for nested quotients gives the same receiver bound one check at a time and shows that, for the step-by-step test, $q_c$ is exact.

For general inputs the same contest becomes genuinely quantum, and the counterexamples recorded here show what a proof must avoid. Replacing the environment entropy by a R\'enyi-2 quantity loses a linear amount on an explicit projector with a rare branch (Proposition~\ref{prop:rare}). Positivity of each hybrid term fails for arbitrary side information (Proposition~\ref{prop:Gneg}), and it fails as well for side information that the channel itself produces (Proposition~\ref{prop:layers}). The sharpened step-by-step receiver test for CSS codes fails uniformly on long even-weight blocks (Proposition~\ref{prop:Zfalse}), although the step inequality itself holds up to $q_c$. On a Hamming layer the first hybrid term is negative in every ordering while the total is positive (Proposition~\ref{prop:cancel}). These failures have a common feature: each concerns a single term of a decomposition, or a single estimate, while the quantity of interest is a sum in which the terms can compensate. On the total-spin-zero sector of the central shell, Lemma~\ref{lem:commute} already reduces the receiver side of the remaining inequality to averages over spin blocks. The environment side is where a new idea is needed.

Two directions seem most promising to us. The first is to push the collision method beyond code states, either to logical states on stabilizer codes or, through the permutation symmetry of Section~\ref{sec:red}, to general inputs on the central shell. The second is to combine the code-state analysis with the permutation-symmetric structures that beat hashing at high noise~\cite{Agarwal26,BL25,Ahmed26}. Those structures are not stabilizer code states, and the constraints of Section~\ref{sec:stab} do not apply to them directly: a permutation-invariant input that beats hashing still does after a small admixture of $I/2^n$, and the resulting full-rank state is stabilized by no nonidentity Pauli operator. Inputs supported entirely in the symmetric subspace satisfy $\Ic\le S(\rho)\le\ln(n+1)$ and cannot beat a positive hashing rate at large $n$. Whether inputs that combine symmetric structure with larger support can beat hashing at low noise, or whether the single-shell inequality rules them out, is the question that remains.

\section*{Data availability}
The code that supports the findings of this article, including the interval-arithmetic certificates and the scripts for all tables and figures, is openly available~\cite{CodeRelease}. No other data were generated or analyzed.

\section*{Conflicts of interest}
The authors declare no competing interests.

\section*{AI Use Disclosure}
Claude Opus 5.5 (Anthropic) and Cursor were used as assistive tools for language refinement and for the implementation and execution of numerical and interval-arithmetic computations. The authors provided all scientific direction, selected the problems and methods, independently verified all mathematical derivations, code, and computational results, and retain full responsibility for the accuracy and integrity of the article.

\appendix
\section{Numerical methods}\label{app:numerics}
All finite computations reported here can be reproduced with the scripts released with this paper~\cite{CodeRelease}. They were written and run with the AI assistance described in the AI Use Disclosure below. The walk quantities are evaluated through exact sums over type classes, the Krawtchouk multipliers in exact rational arithmetic, and all quantities in strongly skewed regimes with \texttt{mpmath} at between $40$ and $260$ digits. Classical code quantities are computed by exact enumeration of all error patterns for lengths up to $12$. Every lemma was additionally checked by exhaustive enumeration on small systems.

\paragraph{Certified computations used in proofs.} Every constant that enters a proof was enclosed in interval arithmetic with outward rounding (\texttt{mpmath.iv}, $40$ digits), starting from exact rational inputs and, for $q_b$, from the closed form of Proposition~\ref{prop:qb}. The enclosures cover: $c_2(q_b)=0.48479812154\ldots$ and $c_{10}(q_b)=0.29719251593\ldots$ (Theorem~\ref{thm:rankone}, Corollary~\ref{cor:parityratio}); the endpoint margins $0.0520790\ldots$ and $0.0048166\ldots$ at $q_+=0.18385$; the witnesses $(\beta/\lambda^2)^{1040}-2082=17.726\ldots$ at $q=0.185$ and $(\beta/\lambda^2)^{234}-470=5.505\ldots$ at $q=0.188$ (Theorem~\ref{thm:ceiling}); the signs of $h_E(w)-\lambda^{2w}$ at the ends of the eight intervals in Proposition~\ref{prop:qw}, together with $2\ell-1>-0.571$ and $A_1>0.816$ at $q=0.183$; the four averaged margins of Table~\ref{tab:parity}; $r_*=0.0459708344\ldots$, $(\beta/\lambda^2)^2<0.015592$ and $\kappa(74.2161)-r_*=2.043\ldots\times10^{-8}$ at $q=0.01$ (Lemma~\ref{lem:flat}); $\beta/(\lambda^2K)=0.3391581\ldots$ (Theorem~\ref{thm:hybridlocal}); and $\sqrt{\pi/a}=10.8903\ldots$ (Proposition~\ref{prop:cancel}). The values in Propositions~\ref{prop:Zfalse} and~\ref{prop:layers} and the counterexample after Theorem~\ref{thm:covering} are exact finite evaluations, checked independently at high precision.

\paragraph{Samples behind the observations.} Observations report computations on finite samples and are not used in proofs. The values in Table~\ref{tab:layers} come from the block formula~\eqref{eq:layers}, which we checked against direct diagonalization for $m\le5$. The projectors in Table~\ref{tab:cert} are defined as follows: with $Q$ an orthonormal basis of the total-spin-zero sector obtained by orthonormalizing the non-crossing singlet pairings in their natural order, and with \texttt{numpy.random.default\_rng(seed)}, draw a complex Gaussian $d_0\times r$ matrix, take the $Q$ factor $W$ of its QR decomposition, and set $P=QW(QW)^\dagger$. The regularization parameter is $\delta=10^{-6}$ and eigenvalues below $10^{-11}$ are treated as zero. As a checksum, the projector with seed $11$ in Table~\ref{tab:cert} satisfies $\tr(PZ_1Z_2)=-4.544784\ldots$. The random samples in the observation after Proposition~\ref{prop:cert} use seeds $100$, $101$ and $102$ for $n=6,8,10$ with ranks drawn uniformly from $\{1,\dots,d_0-1\}$. The reference spectra of $B_0$ and $E_0$ can be checked independently: for $(n,w)=(8,2)$ the nonzero eigenvalues of $B_0$ are $1/98$, $2/441$ and $1/210$ with multiplicities $14$, $84$ and $100$, and those of $E_0$ are $1/882$, $1/147$, $5/882$ and $1/210$ with multiplicities $21$, $21$, $63$ and $100$, which give the shell divergences $D(E_0\|\tau_E)=0.261375508\ldots$ and $D(B_0\|\tau_B)=0.288360335\ldots$.

\bibliographystyle{apsrev4-2}
\bibliography{refs}

@article{Lloyd97,
  author = {Lloyd, Seth},
  title = {Capacity of the noisy quantum channel},
  journal = {Physical Review A},
  volume = {55},
  pages = {1613--1622},
  year = {1997},
  doi = {10.1103/PhysRevA.55.1613}
}

@misc{Shor02,
  author = {Shor, Peter W.},
  title = {The quantum channel capacity and coherent information},
  howpublished = {Lecture notes, MSRI Workshop on Quantum Computation},
  year = {2002}
}

@article{Devetak05,
  author = {Devetak, Igor},
  title = {The private classical capacity and quantum capacity of a quantum channel},
  journal = {IEEE Transactions on Information Theory},
  volume = {51},
  number = {1},
  pages = {44--55},
  year = {2005},
  doi = {10.1109/TIT.2004.839515}
}

@article{DSS98,
  author = {DiVincenzo, David P. and Shor, Peter W. and Smolin, John A.},
  title = {Quantum-channel capacity of very noisy channels},
  journal = {Physical Review A},
  volume = {57},
  pages = {830--839},
  year = {1998},
  doi = {10.1103/PhysRevA.57.830}
}

@article{SS07,
  author = {Smith, Graeme and Smolin, John A.},
  title = {Degenerate quantum codes for {P}auli channels},
  journal = {Physical Review Letters},
  volume = {98},
  pages = {030501},
  year = {2007},
  doi = {10.1103/PhysRevLett.98.030501}
}

@article{FW08,
  author = {Fern, Jesse and Whaley, K. Birgitta},
  title = {Lower bounds on the nonzero capacity of {P}auli channels},
  journal = {Physical Review A},
  volume = {78},
  pages = {062335},
  year = {2008},
  doi = {10.1103/PhysRevA.78.062335}
}

@misc{Agarwal26,
  author = {Agarwal, Avantika and Kalra, Amolak Ratan and Lee, Sungjai and Leung, Debbie and Schaeffer, Luke and Sinha, Pulkit and Smith, Graeme},
  title = {Enhanced quantum capacity thresholds from symmetry},
  year = {2026},
  eprint = {2605.09138},
  archivePrefix = {arXiv},
  primaryClass = {quant-ph}
}

@misc{BL25,
  author = {Bhalerao, Sujeet and Leditzky, Felix},
  title = {Improving quantum communication rates with permutation-invariant codes},
  year = {2025},
  eprint = {2508.09978},
  archivePrefix = {arXiv},
  primaryClass = {quant-ph}
}

@article{LLS18,
  author = {Leditzky, Felix and Leung, Debbie and Smith, Graeme},
  title = {Quantum and private capacities of low-noise channels},
  journal = {Physical Review Letters},
  volume = {120},
  pages = {160503},
  year = {2018},
  doi = {10.1103/PhysRevLett.120.160503}
}

@article{LW17,
  author = {Leung, Debbie and Watrous, John},
  title = {On the complementary quantum capacity of the depolarizing channel},
  journal = {Quantum},
  volume = {1},
  pages = {28},
  year = {2017},
  doi = {10.22331/q-2017-09-19-28}
}

@article{Wat12,
  author = {Watanabe, Shun},
  title = {Private and quantum capacities of more capable and less noisy quantum channels},
  journal = {Physical Review A},
  volume = {85},
  pages = {012326},
  year = {2012},
  doi = {10.1103/PhysRevA.85.012326}
}

@article{HL22,
  author = {Hirche, Christoph and Leditzky, Felix},
  title = {Bounding quantum capacities via partial orders and complementarity},
  journal = {IEEE Transactions on Information Theory},
  volume = {69},
  number = {1},
  pages = {283--297},
  year = {2023},
  doi = {10.1109/TIT.2022.3199578}
}

@article{Hastings09,
  author = {Hastings, Matthew B.},
  title = {Superadditivity of communication capacity using entangled inputs},
  journal = {Nature Physics},
  volume = {5},
  pages = {255--257},
  year = {2009},
  doi = {10.1038/nphys1224}
}

@article{Shor04,
  author = {Shor, Peter W.},
  title = {Equivalence of additivity questions in quantum information theory},
  journal = {Communications in Mathematical Physics},
  volume = {246},
  pages = {453--472},
  year = {2004},
  doi = {10.1007/s00220-003-0981-7}
}

@article{King03,
  author = {King, Christopher},
  title = {The capacity of the quantum depolarizing channel},
  journal = {IEEE Transactions on Information Theory},
  volume = {49},
  number = {1},
  pages = {221--229},
  year = {2003},
  doi = {10.1109/TIT.2002.806153}
}

@article{Griffiths67,
  author={Griffiths, Robert B.}, title={Correlations in {Ising} ferromagnets. {I}},
  journal={Journal of Mathematical Physics}, volume={8}, pages={478--483}, year={1967}, doi={10.1063/1.1705219}}

@article{KellySherman68,
  author={Kelly, D. G. and Sherman, S.}, title={General {Griffiths}' inequalities on correlations in {Ising} ferromagnets},
  journal={Journal of Mathematical Physics}, volume={9}, pages={466--484}, year={1968}, doi={10.1063/1.1664600}}

@article{Ginibre70,
  author={Ginibre, J.}, title={General formulation of {Griffiths}' inequalities},
  journal={Communications in Mathematical Physics}, volume={16}, pages={310--328}, year={1970}, doi={10.1007/BF01646537}}

@article{MacWilliams63,
  author={MacWilliams, F. Jessie}, title={A theorem on the distribution of weights in a systematic code},
  journal={Bell System Technical Journal}, volume={42}, pages={79--94}, year={1963}, doi={10.1002/j.1538-7305.1963.tb04003.x}}

@article{BDSW96,
  author = {Bennett, Charles H. and DiVincenzo, David P. and Smolin, John A. and Wootters, William K.},
  title = {Mixed-state entanglement and quantum error correction},
  journal = {Physical Review A},
  volume = {54},
  number = {5},
  pages = {3824--3851},
  year = {1996},
  doi = {10.1103/PhysRevA.54.3824}
}

@book{MacWilliamsSloane77,
  author = {MacWilliams, F. Jessie and Sloane, Neil J. A.},
  title = {The Theory of Error-Correcting Codes},
  publisher = {North-Holland},
  address = {Amsterdam},
  year = {1977},
  nolink = {}
}

@article{Petz88,
  author = {Petz, D{\'e}nes},
  title = {A variational expression for the relative entropy},
  journal = {Communications in Mathematical Physics},
  volume = {114},
  number = {2},
  pages = {345--349},
  year = {1988},
  doi = {10.1007/BF01225040}
}

@article{HRSF22,
  author = {Hirche, Christoph and Rouz{\'e}, Cambyse and Stilck Fran{\c{c}}a, Daniel},
  title = {On contraction coefficients, partial orders and approximation of capacities for quantum channels},
  journal = {Quantum},
  volume = {6},
  pages = {862},
  year = {2022},
  doi = {10.22331/q-2022-11-28-862}
}

@misc{ZW26,
  author = {Zhu, Chengkai and Wang, Xin},
  title = {Private communication via zero-private-capacity quantum channels},
  year = {2026},
  eprint = {2609.10520},
  archivePrefix = {arXiv},
  primaryClass = {quant-ph}
}

@misc{Ahmed26,
  author = {Ahmed, Rabsan Galib and Bhalerao, Sujeet and Lee, Sungjai and Leditzky, Felix and Leung, Debbie and Schaeffer, Luke and Smith, Graeme},
  title = {A depolarizing choir sings in {G}aussian harmony},
  year = {2026},
  eprint = {2609.39747},
  archivePrefix = {arXiv},
  primaryClass = {quant-ph}
}

@article{Harris60,
  author = {Harris, T. E.},
  title = {A lower bound for the critical probability in a certain percolation process},
  journal = {Mathematical Proceedings of the Cambridge Philosophical Society},
  volume = {56},
  number = {1},
  pages = {13--20},
  year = {1960},
  doi = {10.1017/S0305004100034241}
}

@article{FKG71,
  author = {Fortuin, C. M. and Kasteleyn, P. W. and Ginibre, J.},
  title = {Correlation inequalities on some partially ordered sets},
  journal = {Communications in Mathematical Physics},
  volume = {22},
  pages = {89--103},
  year = {1971},
  doi = {10.1007/BF01651330}
}

@article{BoteroMejia18,
  author = {Botero, Alonso and Mej{\'\i}a, Jos{\'e}},
  title = {Universal and distortion-free entanglement concentration of multiqubit quantum states in the {W} class},
  journal = {Physical Review A},
  volume = {98},
  pages = {032326},
  year = {2018},
  doi = {10.1103/PhysRevA.98.032326}
}

@misc{CodeRelease,
  author = {Khodaiemehr, Hassan and Feng, Chen},
  title = {Code for ``{On the Low-Noise Quantum Capacity of the Depolarizing Channel}''},
  year = {2026},
  howpublished = {\url{REPOSITORY-URL}},
  note = {Zenodo DOI to be added}
}

\end{document}